\documentclass[%
 aip,
 amsmath,amssymb,
 reprint,%
]{revtex4-1}
\usepackage{graphicx}
\usepackage{braket}
\usepackage{bm}
\usepackage[utf8]{inputenc}
\usepackage[T1]{fontenc}
\usepackage{mathptmx}
\usepackage{etoolbox}
\usepackage{stackengine}
\usepackage{subcaption}
\usepackage{algorithm}
\usepackage{algpseudocode}
\usepackage{comment}

\def \bs#1{\boldsymbol{#1}}

\def \wco{$\text{W(CO)}_6$}
\def \wcco{$\text{W(}^{13}\text{CO)}_6$}

\usepackage{xcolor}

\makeatletter
\def\@email#1#2{%
 \endgroup
 \patchcmd{\titleblock@produce}
  {\frontmatter@RRAPformat}
  {\frontmatter@RRAPformat{\produce@RRAP{*#1\href{mailto:#2}{#2}}}\frontmatter@RRAPformat}
  {}{}
}%
\makeatother

\begin{document}
\renewcommand\stacktype{L}

\preprint{AIP/123-QED}


\title{Symplectic Kernel Polynomial Method for Large Polaritonic Systems}

\author{Tuan H. Nguyen} 
\affiliation{Department of Chemistry and Cherry Emerson Center for Scientific Computation, Emory University, Atlanta, GA, 30322}

\author{Kaihong Sun}
\affiliation{Department of Chemistry and Bioscience, Aalborg University, Aalborg, Denmark}

\author{Enes Suyabatmaz} 
\affiliation{Department of Physics, Emory University, Atlanta, GA, 30322}

\author{Raphael F. Ribeiro}
\email[]{raphael.ribeiro@emory.edu}
\affiliation{Department of Chemistry and Cherry Emerson Center for Scientific Computation, Emory University, Atlanta, GA, 30322}

\date{\today}

\begin{abstract}

Simulating molecular disorder and multimode light-matter coupling often requires large polaritonic models for which direct symplectic diagonalization is computationally prohibitive. In this work, we introduce the Symplectic Kernel Polynomial Method (Symp-KPM) to efficiently compute spectral observables—such as projected local densities of states (LDOSs) and generalized participation ratios (GPRs)—for large quadratic bosonic systems. By combining Symp-KPM with the nonuniform fast Fourier transform, we achieve quasi-linear computational cost and linear memory scaling at fixed spectral resolution. We demonstrate this scalability by computing LDOSs and GPRs for $600{,}000$ vibrational modes coupled to approximately $600{,}000$ photonic modes in 35 minutes on two NVIDIA A100 GPUs. Applied to an equimolar mixture of \wco{} and \wcco{} in a multimode Fabry--P\'erot cavity, Symp-KPM resolves the lower-, middle-, and upper-polariton bands and reveals how microcavity tuning controls their spectral extent while energetic disorder drives localization near the bare vibrational resonances. These developments enable efficient spectral and delocalization analyses of mesoscopic light-matter systems and provide a foundation for broader applications to general quadratic bosonic Hamiltonians.

\end{abstract}

\maketitle
  
\section{Introduction}
Strong coupling between confined electromagnetic modes and material excitations gives rise to hybrid light-matter states known as polaritons \cite{hopfield1958theory,agranovich1960dispersion,lidzey1998strong,ebbesen2016hybrid,feist2018polaritonic,ribeiro2018polariton,herrera2020molecular,taoli2022molecular,mandal2023theoretical}. Their potential applications include enhanced molecular energy transport \cite{orgiu2015conductivity, rozenman2018long,pandya2022tuning,pan2023remarkable, xu2023ultrafast,sandik2025cavity}, infrared sensing \cite{lu2025harnessing,zou2026calcite}, low-threshold lasing \cite{schneider2013electrically, kim2016coherent,wei2019low}, optical computing \cite{mirek2021neuromorphic,kavokin2022polariton, xu2026neural,sharma2026toward}, and chemical control through microcavity-induced changes in molecular dynamics \cite{thomas2016ground, thomas2019,hirai2020modulation,ahn2023,nagarajan2021chemistry}.

Almost all molecular polariton experiments occur in the collective regime involving a large number of molecules and multiple spatially varying modes of the electromagnetic field. Molecular disorder and spatially varying electromagnetic fields can play an important role by, e.g., changing the composition and localization properties of polariton modes \cite{agranovich2003cavity, litinskaya2006loss, litinskaya2008propagation, suyabatmaz2023vibrational, ribeiro2022multimode, cohn2022vibrational, engelhardt2022unusual, allard2022disorder, gera2022effects, bradbury2024stochastic, bhuyan2026quantifying}. Understanding these features requires models that resolve the microscopic structure of molecular ensembles and their coupling to electromagnetic modes, together with computational methods that remain efficient at large system sizes.

Recent advances towards a characterization of large polaritonic systems include matrix-product-state methods for the dynamics of disordered Holstein--Tavis--Cummings models \cite{li2026molecular}, sparse-matrix and Chebyshev-propagation approaches for polariton dynamics and spectra \cite{mondal2025polariton}, stochastic Chebyshev expansions for linear spectra and densities of states \cite{weight2025stochastic}, reduced few-molecule models for collective observables in the large-\(N\) regime \cite{perez2023simulating}, and scalable Green's-function approaches for vibrationally dressed molecular polaritons \cite{ying2026vibrational}. Stochastic methods have also enabled spectral calculations for two-dimensional systems containing up to \(10^8\) interacting dye molecules, using the rotating-wave approximation and a restricted set of photonic wavevectors \cite{bradbury2024stochastic}. These developments substantially expand the accessible system sizes. Nevertheless, scalable methods that simultaneously retain all terms in the light-matter interaction, multiple photon modes, and spatially disordered couplings remain comparatively underdeveloped, particularly for resolving both spectral composition and molecular or photonic participation in polariton normal modes.

Dense symplectic diagonalization generally requires \(\mathcal{O}(N^3)\) operations and \(\mathcal{O}(N^2)\) storage for \(N\) degrees of freedom \cite{golub2013matrix}. Many observables, especially in large systems, however, only probe spectral densities rather than individual eigenmodes. The kernel polynomial method (KPM) approximates such quantities through recursive Chebyshev expansions involving matrix-vector products \cite{weisse2006kernel}. Its cost can scale linearly with system size when these products can be implemented efficiently, and the expansion order and stochastic sample count are fixed. KPM has been successfully used to calculate densities of states \cite{smith2017disorder, beltukov2013ioffe}, optical spectra \cite{weight2025stochastic,liu2025absorption}, transition rates \cite{kang2024effect}, Bogoliubov--de Gennes Green's functions \cite{covaci2010efficient}, and correlation and response functions \cite{weisse2006kernel}.

Of particular relevance to the present work, Lane et al. adapted KPM to calculate dynamical correlation functions in linear spin-wave theory, which likewise involves quadratic bosonic Hamiltonians \cite{lane2024kernel}. Here, we develop a KPM-based framework for evaluating projected spectral densities and participation measures of quadratic light-matter Hamiltonians without explicit symplectic diagonalization. This framework provides a foundation for future investigations of Anderson transitions and mobility edges in polaritonic materials \cite{anderson1958absence, mott1987mobility, evers2008anderson}. 

We introduce the Symplectic Kernel Polynomial Method (Symp-KPM) to compute projected local densities of states and generalized participation ratios \cite{murphy2011generalized}. For the multimode vibrational-polariton model considered here, we also employ nonuniform fast Fourier transforms to significantly accelerate the computation of the spatially dependent light-matter coupling \cite{shih2021cufinufft}. The resulting implementation has quasi-linear computational cost and linear memory requirements. By using a tailored stochastic recursion, we also estimate local spectral weights across the molecular and photonic bases, enabling generalized participation ratio evaluation with runtimes comparable to LDOS calculations, although with greater memory requirements.

We demonstrate Symp-KPM for an equimolar mixture of \wco{} and \wcco{} coupled to a multimode optical cavity, motivated by experiments on vibrational strong coupling \cite{xiang2020intermolecular}. Generalized participation ratio computations containing $600{,}000$ vibrational modes and approximately $600{,}000$ photonic modes, totaling $2.4\times 10^6$ phase-space variables, require about 35 minutes per configuration on two NVIDIA A100 GPUs with \(80~\mathrm{GB}\) of memory each. The species-resolved vibrational and photonic spectra reveal lower-, middle-, and upper-polariton bands and illustrate how microcavity tuning and molecular disorder modify their spectral distributions and participation in a weakly disordered regime.

Section~II reviews symplectic diagonalization of quadratic bosonic Hamiltonians and defines the projected spectral and participation observables studied here. Section~III introduces our Symp-KPM formulation for projected local densities of states and generalized participation ratios. Section~IV describes the multimode vibrational-polariton model and our NUFFT-accelerated matrix-vector multiplication algorithm. Section~V examines computational performance and analyzes the spectral and participation properties of an equimolar \wco{}/\wcco{} mixture under vibrational strong coupling. Finally, we summarize our findings and discuss future directions in Sec.~VI.

\section{Background}

\subsection{Symplectic diagonalization of quadratic Hamiltonians} \label{subsec:s-diag}
The method developed in this work applies to bosonic systems governed by a general positive-definite quadratic Hamiltonian,
\begin{align}\label{eq:gen_hamiltonian}
    H = \frac{1}{2}\sum_{i,j=1}^{N}
    \left(
        l_{ij} q_i q_j + g_{ij} p_i p_j
    \right)
    + \frac{1}{2}\sum_{i,j=1}^{N} v_{ij}
    \left(q_i p_j + p_j q_i\right),
\end{align}
where $i = 1, \ldots, N$ labels the local modes, $q_i$ and $p_i$ are their canonical position and momentum operators satisfying $[q_i, p_j] = i\hbar\delta_{ij}$, $l_{ij}$ and $g_{ij}$ are real symmetric coefficients, and $v_{ij} \in \mathbb{R}$. Collecting the canonical operators into the $2N$-component phase-space vector
\begin{align}
    \bs{x} = \left[q_1, \ldots, q_N, p_1, \ldots, p_N\right]^{\mathrm{T}},
\end{align}
the Hamiltonian can be expressed as
\begin{align}\label{eq:pseudo-hessian}
    H(\bs{x}) = \frac{1}{2} \bs{x}^{\mathrm{T}} K \bs{x}, 
    \quad 
    K = \begin{pmatrix} 
        L & V \\ 
        V^{\mathrm{T}} & G
    \end{pmatrix},
\end{align}
where $L$ and $G$ are real $N \times N$ symmetric matrices with elements $[L]_{ij} = l_{ij}$ and $[G]_{ij} = g_{ij}$, and $V$ is a real $N \times N$ matrix with $[V]_{ij} = v_{ij}$.

Our goal is to obtain global and local
spectral measures, such as the
projected density of normal modes and participation ratios, for large bosonic systems modeled by Eq.~\eqref{eq:gen_hamiltonian}. These observables are determined by the normal-mode frequencies and their local-mode decompositions. Formally, diagonalizing $H$ requires a linear symplectic transformation $S \in \mathrm{Sp}(2N, \mathbb{R})$ that preserves the symplectic form $J$ while diagonalizing the positive-definite (pseudo-Hessian) matrix $K$:
\begin{align} \label{eq:williamson}
   & S^{\mathrm{T}} J S = J, ~~ J =
    \begin{bmatrix}
        0_N & I_N\\
        -I_N & 0_N
    \end{bmatrix},\\
    & S^{\mathrm{T}}KS = 
    \operatorname{diag}
    (\omega_1,\ldots,\omega_N,\omega_1,\ldots,\omega_N),
\end{align}
where $I_N$ and $0_N$ denote the $N\times N$ identity and zero matrices, respectively, and 
$\omega_r > 0$ ($r = 1,\ldots,N$) are normal-mode frequencies.  In terms of the normal-mode coordinates $\bs{X} \equiv [Q_1, \ldots, Q_N, P_1, \ldots, P_N]^{\mathrm{T}} = S^{-1}\bs{x}$, the Hamiltonian decouples into $N$ independent harmonic oscillators: 
\begin{align} H = \frac{1}{2}\bs{X}^{\mathrm{T}} \Lambda \bs{X} = \frac{1}{2}\sum_{r=1}^{N} \omega_r \left(Q_r^2 + P_r^2\right). \end{align}

The existence of normal-mode transformations for
any positive-definite $K$ is guaranteed by Williamson's theorem \cite{williamson1936algebraic}. Numerical procedures to obtain $S$ and $\Lambda$ are well known \cite{colpa1978diagonalization,simon1999congruences} and are implemented in standard packages \cite{killoran2019strawberry}, but they are computationally impractical for large systems due to their $\mathcal{O}(N^3)$ scaling.

To quantify the local-mode decomposition of each normal mode, it is convenient to pass from real phase-space coordinates to bosonic annihilation and creation operators. Defining the local-mode operators $a_i$ ($i = 1, \ldots, N$) and normal-mode operators $b_r$ ($r = 1, \ldots, N$) as 
\begin{align} a_i &= \sqrt{\frac{m_i\omega_i^{(0)}}{2\hbar}}\, q_i + \frac{i p_i}{\sqrt{2\hbar m_i\omega_i^{(0)}}}, 
\\ b_r &= \frac{Q_r + i P_r}{\sqrt{2\hbar}}, \end{align} where $m_i$ and $\omega_i^{(0)}$ are the reference mass 
and bare frequency of local mode $i$, the normal-mode Hamiltonian becomes 
\begin{align} H = \sum_{r=1}^{N} \hbar\omega_r \left(b_r^{\dagger} b_r + \frac{1}{2}\right). \end{align} 
In this representation, the linear relation $\bs{X} = S^{-1}\bs{x}$ induces a Bogoliubov transformation \cite{bogoliubov1947theory, hopfield1958theory} expressing each normal-mode operator in terms of the local-mode operators: 
\begin{align}\label{eq:b_decomp} b_r = \sum_{i=1}^{N} \left(U_{ir} a_i + W_{ir} a_i^{\dagger}\right), 
\end{align} where the complex matrices $U$ and $W$ are determined directly from $S$. The canonical commutation relation $[b_r, b_r^{\dagger}] = 1$ enforces the normalization condition $\sum_{i=1}^{N} (|U_{ir}|^2 - |W_{ir}|^2) = 1$, which naturally defines the Hopfield weight \cite{hopfield1958theory} of local mode $i$ in normal mode $r$: \begin{align}\label{eq:hopfield_coef} w_{ir} = |U_{ir}|^2 - |W_{ir}|^2, \qquad \sum_{i=1}^{N} w_{ir} = 1. \end{align} Together, the normal-mode frequencies $\omega_r$ and Hopfield weights $w_{ir}$ provide all information required to obtain the spectral observables relevant to this work.

\subsection{Spectral observables}\label{subsec:PR}

In this work, we focus on spectral observables accessible from normal-mode frequencies and Hopfield weights. First, the projected local density of states (LDOS) is defined as
\begin{align}\label{eq:pDOS_define}
    \rho(\omega;P)
    =\sum_{r=1}^{N}
    \left(\sum_{i\in P}w_{ir}\right)
    \delta(\omega-\omega_r),
\end{align}
where $P \subseteq \{1,\ldots,N\}$ is a subset of local-mode indices and $\omega_r$ is the $r$th normal-mode frequency. For example, setting $P$ to the subset of photonic modes gives the photonic LDOS, which is directly probed by linear optical spectroscopy \cite{novotny2006principles}.

Next, we define the participation ratio (PR) of a normal mode $r$ over the subset $P$ as 
\begin{align}\label{eq:pr}
    \mathrm{PR}(r;P)
    =
    \frac{
        \left(\sum_{i\in P}w_{ir}\right)^2
    }{
        \sum_{i\in P}w_{ir}^2
    }.
\end{align}
This quantity ranges from $1$ (when the mode weight is concentrated on a single local mode in $P$) to $|P| \equiv \sum_{i \in P} 1$ (when the mode is uniformly distributed across all $|P|$ local modes in the subset $P$). When $P$ includes all local modes, normalization $\sum_i w_{ir}=1$ reduces Eq.~\eqref{eq:pr} to $\mathrm{PR}(r) = \left(\sum_{i=1}^{N} w_{ir}^2\right)^{-1}$. Both the PR and its reciprocal, the inverse participation ratio (IPR), are widely used to quantify eigenmode localization \cite{bell1970atomic, wegner1980inverse}.

An alternative quantity for participation is the generalized participation ratio (GPR), defined in terms of the single-mode LDOSs as \cite{murphy2011generalized}:
\begin{align}\label{eq:gpr}
    \mathrm{GPR}(\omega; P)
    =
    \frac{
        \left[\sum_{i \in P} \rho_i(\omega)\right]^2
    }{
        \sum_{i \in P} \rho_i^2(\omega)
    },
\end{align}
where $\rho_i(\omega)$ denotes the LDOS projected onto local mode $i$, evaluated at a common finite spectral resolution for all modes. This LDOS-based metric has been used to characterize localization and delocalization across a wide range of systems \cite{song2008dynamical, murphy2011generalized, stumper2023localization, vzonda2019gapless, hu2020machine, guo2021thermal, tyagi2026machine, smorka2020electronic, vzonda2019nonequilibrium}.

To clarify the relationship between the GPR and the mode-resolved PR, we adapt the analysis of Murphy \emph{et al.} \cite{murphy2011generalized}. At finite spectral resolution, the single-mode LDOS 
$\rho_i(\omega)$ can be expressed as
\begin{align}
    \rho_i(\omega) = 
    \sum_{r=1}^{N} w_{ir}\, \delta_\eta(\omega - \omega_r),
\end{align}
where $\delta_\eta(\omega-\omega_r)$ is a regularized representation of
$\delta(\omega-\omega_r)$ with finite spectral width. Squaring $\rho_i(\omega)$ and summing over $i \in P$ gives
\begin{align}
\begin{split}
    \sum_{i \in P} \rho_i^2(\omega)
    &= \sum_{r=1}^{N} \delta_\eta^2(\omega - \omega_r) \sum_{i \in P} w_{ir}^2 \\
    &\quad + 2 \sum_{r < s} \delta_\eta(\omega - \omega_r) \delta_\eta(\omega - \omega_s) \sum_{i \in P} w_{ir} w_{is}.
\end{split}
\end{align}
Introducing the total projected Hopfield weight of normal mode $r$, $W_r(P) = \sum_{i\in P} w_{ir}$, and the corresponding normalized local weight distribution $p_{ir}(P) = w_{ir}/W_r(P)$ (for modes with $W_r(P)\neq 0$), the mode-resolved PR in Eq.~\eqref{eq:pr} can be written as 
\begin{align}
    \mathrm{PR}(r; P) = \left[\sum_{i \in P} p_{ir}^2(P)\right]^{-1}.
\end{align}
We further define the fractional spectral contribution of eigenmode $r$ at frequency $\omega$ as
\begin{align}
   c_r(\omega;P)
    =
    \frac{W_r(P)\delta_\eta(\omega-\omega_r)}
    {\sum_s W_s(P)\delta_\eta(\omega-\omega_s)},
\end{align}
and the spatial overlap between the normalized local weight
distributions of eigenmodes $r$ and $s$ as
\begin{align}
    C_{rs}(P)
    =
    \sum_{i\in P}p_{ir}(P)p_{is}(P).
\end{align}
Substituting these definitions into Eq.~\eqref{eq:gpr} yields the inverse GPR:
\begin{align}\label{eq:gpr_pr_relation}
    \frac{1}{\mathrm{GPR}(\omega; P)}
    =
    \sum_{r=1}^{N} \frac{c_r^2(\omega; P)}{\mathrm{PR}(r; P)}
    + 2 \sum_{r < s} c_r(\omega; P) c_s(\omega; P) C_{rs}(P).
\end{align}
Equation~\eqref{eq:gpr_pr_relation} shows that the GPR depends not only on the participation ratios of the individual
eigenmodes contributing at frequency $\omega$, but also on
the overlap between their local weight distributions.
When a single resolved eigenmode dominates the spectral density, 
$c_r(\omega;P) \approx 1$ for that mode and the GPR reduces 
to $\mathrm{PR}(r; P)$. At finite spectral resolution, however, multiple eigenmodes
may contribute simultaneously, and the GPR measures the
participation of their combined local spectral profile rather
than that of any single eigenmode.

For instance, two spatially nonoverlapping localized eigenmodes ($C_{rs}(P) =0$) with equal spectral contributions ($c_r = c_s = 1/2$) and unit PR give $\mathrm{GPR}(\omega;P)=2$, despite neither mode being delocalized. Consequently, the accumulation of localized or weakly delocalized eigenmodes within the same spectral window can lead to large GPR values, particularly in regions of high spectral density. 
Nevertheless, provided that the spectral resolution is chosen consistently and trends are interpreted alongside the underlying density of states, the GPR reliably distinguishes localized from delocalized spectral regimes in large systems \cite{song2008dynamical, murphy2011generalized}.

\section{Symplectic Kernel Polynomial Method}

\begin{figure*}[t]
\begin{minipage}{\linewidth}
\begin{algorithm}[H]
\small
\caption{Matrix-free Symp-KPM for projected LDOS.}
\label{alg:hkpm}
\begin{algorithmic}[1]
\Require Real symmetric positive-definite operator $K$ of
    dimension $2N$; canonical matrix $J$ of the same dimension;
    canonical-pair projectors $\{\Pi_P\}$; number of moments $M \geq 1$;
    number of probes $N_v \geq 1$; spectral padding $\eta > 1$;
    positive-frequency grid
\State Estimate $\widehat{\omega}_{\max}$ as the square root
    of the dominant eigenvalue of $-(JK)^2$ by power iteration
\State Set $a \gets \eta \widehat{\omega}_{\max}$, with sufficient
    padding $\eta$ to ensure that $a > \omega_{\max}$
\State Generate Jackson kernel coefficients $g_0, \ldots, g_{M-1}$
\State Sample $V = [\bs{v}_1, \ldots, \bs{v}_{N_v}]$ with independent
    Rademacher entries
\State $R \gets \operatorname{LanczosSqrtAction}(K, V) \approx K^{1/2} V$
\Comment{Apply $K^{1/2}$ to each probe without forming $K^{1/2}$ explicitly.}
\For{each projector $\Pi_P$}
    \State $B_P \gets i \Pi_P J \Pi_P R$
\EndFor
\State $A_0 \gets R$
\For{$n = 0, \ldots, M-1$}
    \If{$n = 1$}
        \State $A_1 \gets i K J A_0 / a$
    \ElsIf{$n \geq 2$}
        \State $A_n \gets 2 i K J A_{n-1} / a - A_{n-2}$
    \EndIf
    \For{each projector $\Pi_P$}
        \State $\displaystyle
        \widehat{\mu}_n(P) \gets
        \operatorname{Re} \frac{1}{N_v}
        \sum_{l=1}^{N_v}
        (B_P)_{:l}^{\dagger} (A_n)_{:l}$
    \EndFor
    \State Discard recurrence blocks no longer needed
\EndFor
\For{each projector $\Pi_P$ and grid frequency $0 < \omega < a$}
    \State $x \gets \omega / a$
    \State $\displaystyle
    \widehat{\rho}(\omega; P) \gets
    \frac{
        g_0 \widehat{\mu}_0(P)
        + 2 \sum_{n=1}^{M-1} g_n \widehat{\mu}_n(P) T_n(x)
    }{
        \pi a \omega \sqrt{1 - x^2}
    }$
\EndFor
\State \Return $\widehat{\rho}(\omega; P)$ for each projector
\end{algorithmic}
\end{algorithm}
\end{minipage}
\end{figure*}

\subsection{Symp-KPM for projected local densities of states} \label{subsec:kpm}

The $\mathcal{O}(N^3)$ computational cost of exact symplectic diagonalization severely limits the size of accessible systems \cite{golub2013matrix, houde2024matrix}. We therefore adapt polynomial-expansion techniques \cite{weisse2006kernel} to estimate the symplectic spectral observables of quadratic bosonic Hamiltonians directly, without explicit diagonalization. We refer to the resulting approach as the Symplectic Kernel Polynomial Method (Symp-KPM).

As discussed in Sec.~\ref{subsec:s-diag}, symplectic diagonalization differs fundamentally from conventional Euclidean diagonalization. Extending the KPM to symplectic spectral observables therefore requires identifying both a suitable Hermitian operator whose spectral density can be expanded in Chebyshev polynomials and an appropriate representation of the local spectral weights.

Combining $S^{\mathrm{T}} J S = J$ with $S^{\mathrm{T}} K S = \Lambda$ in Eq.~\eqref{eq:williamson} yields the similarity relation
\begin{align}
    S^{-1} (i J K) S = i J \Lambda,
\end{align}
whose eigenvalues are $\pm \omega_r$ ($r = 1, \ldots, N$). Thus, the normal-mode frequencies are determined by the spectrum of $iJK$ (equivalently, $\det(iJK - \omega I_{2N}) = 0$). Although $iJK$ is generally non-Hermitian, it is similar to the Hermitian matrix
\begin{align}\label{eq:H_omega}
    H_\omega = i K^{1/2} J K^{1/2},
\end{align}
which shares the same spectrum and is amenable to Chebyshev polynomial expansion.

The remaining task is to express the Hopfield weights entering the LDOS in Eq.~\eqref{eq:pDOS_define} in terms of $H_\omega$. In conventional KPM, the LDOS associated with a subset of local modes $P$ takes the form $\rho(\omega; P) = \operatorname{Tr}\left[\mathcal{P}(P) \delta(\omega - H_\omega)\right]$, where $\mathcal{P}(P)$ projects onto the modes in $P$. In the symplectic setting, the local spectral weights are instead governed by the Hopfield coefficients. Expressing these coefficients in the creation and annihilation representation via Eqs.~\eqref{eq:b_decomp} and \eqref{eq:hopfield_coef} and transforming back to the position and momentum representation yields the symplectic LDOS:
\begin{align}\label{eq:pdos}
    \rho(\omega; P)
    = \frac{1}{\omega}
    \operatorname{Tr}\left[
        N_\omega(P) \delta(\omega - H_\omega)
    \right], \qquad \omega > 0,
\end{align}
where
\begin{align}
    N_\omega(P) = i K^{1/2} \Pi_P J \Pi_P K^{1/2}.
\end{align}
Here, $\Pi_P$ is the diagonal projector onto the canonical coordinate pairs associated with the local modes in $P$; its diagonal entries equal unity at the positions corresponding to $q_i$ and $p_i$ for $i \in P$, and zero elsewhere. A detailed derivation of Eq.~\eqref{eq:pdos} is provided in the Supporting Information.

The structure of $N_\omega(P)$ mirrors that of $H_\omega$, with the symplectic matrix $J$ restricted to the selected canonical coordinate pairs. In particular, when $P$ includes all local modes, $\Pi_P = I_{2N}$ and $N_\omega(P) = H_\omega$; the prefactor $1/\omega$ then ensures that each positive-frequency normal mode contributes unit spectral weight, recovering the total DOS. Moreover, since $H_\omega$ is Hermitian and $\Pi_P$ is real and diagonal, $N_\omega(P)$ is also Hermitian.

To apply the Chebyshev expansion, we first rescale the spectrum of $H_\omega$. Because its eigenvalues occur in $\pm \omega_r$ pairs \cite{nicacio2021williamson}, only the largest frequency $\omega_{\max}$ is required to determine a symmetric spectral interval. We estimate the dominant eigenvalue of $(iJK)^2 = -(JK)^2$ via power iteration and take its square root to obtain $\widehat{\omega}_{\max}$. Setting
\begin{align}
    a = \eta \widehat{\omega}_{\max},
    \qquad
    \widetilde{H}_\omega = \frac{H_\omega}{a},
    \qquad
    x = \frac{\omega}{a},
\end{align}
with padding factor $\eta > 1$ chosen so that $a > \omega_{\max}$, the full spectrum of $\widetilde{H}_\omega$ lies within $(-1, 1)$ and the positive-frequency branch lies within $(0, 1)$.

Using $M$ Chebyshev moments, the projected LDOS is approximated as \cite{weisse2006kernel}
\begin{align}\label{eq:cheb_approx}
    \rho(\omega; P)
    \approx
    \frac{
        g_0 \mu_0(P)
        + 2 \sum_{n=1}^{M-1} g_n \mu_n(P) T_n(x)
    }{
        \pi a \omega \sqrt{1 - x^2}
    },
    \qquad 0 < \omega < a,
\end{align}
where $T_n$ is the Chebyshev polynomial of the first kind of degree $n$, and $g_n$ are the Jackson damping coefficients used to suppress Gibbs oscillations from finite truncation \cite{jackson1911genauigkeit, jackson1912approximation}. The Chebyshev moments associated with the projector $\Pi_P$ are
\begin{align}\label{eq:moment}
    \mu_n(P)
    =
    \operatorname{Tr}\left[
        N_\omega(P) T_n(\widetilde{H}_\omega)
    \right].
\end{align}

We estimate these traces stochastically using the Hutchinson estimator \cite{hutchinson1989stochastic}:
\begin{align}\label{eq:stochastic_moment}
    \widehat{\mu}_n(P)
    =
    \operatorname{Re}
    \frac{1}{N_v}
    \sum_{l=1}^{N_v}
    \bs{v}_l^{\mathrm{T}}
    N_\omega(P) T_n(\widetilde{H}_\omega)
    \bs{v}_l,
\end{align}
where $\bs{v}_l \in \{-1, 1\}^{2N}$ are independent Rademacher probe vectors and $N_v$ is the number of probes. Since $\mathbb{E}[\bs{v}_l \bs{v}_l^{\mathrm{T}}] = I_{2N}$, this estimator is unbiased when the matrix actions are evaluated exactly.

Direct application of $\widetilde{H}_\omega$ would require repeated multiplication by $K^{1/2}$ (Eq.~\eqref{eq:H_omega}). To avoid this cost, we use the similarity identity
\begin{align}\label{eq:trace_of_power}
\begin{split}
    \bs{v}_l^{\mathrm{T}} N_\omega(P) \widetilde{H}_\omega^{\,n} \bs{v}_l
    &=
    \bs{v}_l^{\mathrm{T}} K^{1/2} (i \Pi_P J \Pi_P)
    \left(\frac{i K J}{a}\right)^n
    K^{1/2} \bs{v}_l \\
    &=
    \bs{\alpha}_l^{\mathrm{T}} (i \Pi_P J \Pi_P)
    \left(\frac{i K J}{a}\right)^n
    \bs{\alpha}_l,
\end{split}
\end{align}
where $\bs{\alpha}_l = K^{1/2} \bs{v}_l$. By linearity, this identity holds for any polynomial in $\widetilde{H}_\omega$, including $T_n(\widetilde{H}_\omega)$. Consequently, the square-root action is required only once per probe, and all subsequent Chebyshev iterations involve only matrix-vector products with $K$ and $J$.

We evaluate $\bs{\alpha}_l = K^{1/2} \bs{v}_l$ using the Lanczos matrix-function algorithm \cite{musco2018stability}, which constructs a low-dimensional tridiagonal matrix $T$ in the Krylov subspace generated by $K$ and $\bs{v}_l$ whose eigenvalues approximate the extremal eigenvalues of $K$ \cite{golub2013matrix}. Every ten Lanczos iterations, we evaluate the current approximation to $K^{1/2} \bs{v}_l$ and compute its root-mean-square difference from the previous checkpoint,
\begin{align}
    \mathrm{RMSD}
    =
    \sqrt{\frac{
            \sum_{l=1}^{N_v} \left\|\bs{\alpha}_l^{\mathrm{new}}
            - \bs{\alpha}_l^{\mathrm{old}}\right\|_2^2
    }{2 N N_v}},
\end{align}
where $\|\bs{X}\|_2 = \sqrt{\bs{X}^{\mathrm{T}} \bs{X}}$ denotes the Euclidean norm. The iteration terminates when $\mathrm{RMSD} < \epsilon_{\mathrm{Lanczos}}$ for a prescribed tolerance $\epsilon_{\mathrm{Lanczos}}$. We also monitor the eigenvalues of $T$, which approximate the extremal eigenvalues of $K$, to verify that they remain positive throughout.

The vectors $\bs{\alpha}_l^{[n]} = T_n(i K J / a) \bs{\alpha}_l$ are evaluated recursively via the three-term Chebyshev recurrence,
\begin{align}
\begin{split}
    \bs{\alpha}_l^{[0]} &= \bs{\alpha}_l, \\
    \bs{\alpha}_l^{[1]} &= \frac{i K J}{a} \bs{\alpha}_l^{[0]}, \\
    \bs{\alpha}_l^{[n+1]} &= \frac{2 i K J}{a} \bs{\alpha}_l^{[n]} - \bs{\alpha}_l^{[n-1]}.
\end{split}
\end{align}
The Chebyshev moment estimator then takes the form
\begin{align}\label{eq:moment_recurrence}
    \widehat{\mu}_n(P)
    =
    \operatorname{Re}
    \frac{1}{N_v}
    \sum_{l=1}^{N_v}
    \left(\bs{\alpha}_l^{[0]}\right)^{\dagger}
    i \Pi_P J \Pi_P
    \bs{\alpha}_l^{[n]}.
\end{align}
Because the recurrence vectors $\bs{\alpha}_l^{[n]}$ are independent of $P$, they can be reused to compute multiple projected LDOSs simultaneously.

Algorithm~\ref{alg:hkpm} summarizes the complete procedure. The computational cost is dominated by matrix-vector products with $K$ during spectral-scale estimation, Lanczos square-root evaluation, and the Chebyshev recurrence. In contrast, applying $J$ requires $\mathcal{O}(N)$ operations per probe, while applying the diagonal projectors and accumulating moments require $\mathcal{O}(N)$ operations per probe and projector. For fixed numbers of moments, probes, and projectors, the overall scaling with system size is therefore governed by the cost of a matrix-vector product with $K$. Because only a constant number of recurrence blocks must be retained at any step, vector storage also scales linearly with $N$ for fixed $N_v$ and number of projectors. Efficient, problem-specific implementations of the action of $K$ on vectors are thus central to the scalability of Symp-KPM.

\subsection{Symp-KPM for the generalized participation ratio}
Evaluating the GPR via Eq.~\eqref{eq:gpr} requires the LDOS of each local mode in $P$. Rather than applying Algorithm~\ref{alg:hkpm} with individual canonical-pair projectors, these moments can be accumulated directly using the component-wise estimator
\begin{align}\label{eq:local_moments}
    \widehat{\mu}_{nj}
    =
    \operatorname{Re}\frac{i}{N_v}
    \sum_{l=1}^{N_v}
    \left[
        \left(\bs{\alpha}_l^{[0]}\right)_j
        \left(\bs{\alpha}_l^{[n]}\right)_{j+N}
        -
        \left(\bs{\alpha}_l^{[0]}\right)_{j+N}
        \left(\bs{\alpha}_l^{[n]}\right)_j
    \right],
\end{align}
where $\widehat{\mu}_{nj}$ estimates the $n$th Chebyshev moment for local mode $j$. Equation~\eqref{eq:local_moments} follows directly from Eq.~\eqref{eq:moment_recurrence} by restricting $\Pi_P$ to the canonical pair $(q_j, p_j)$ (see the Supporting Information). Because the initial transformed probes $\bs{\alpha}_l^{[0]}$ are real, no complex conjugation is required.

All local moments can be accumulated during a single Chebyshev recurrence without explicitly constructing individual projectors or repeating matrix-vector products with $K$, and the component-wise operations vectorize over both local-mode and probe indices. Algorithm~\ref{alg:hkpm_gpr} summarizes this procedure. It also introduces a partition $\mathcal{G}(P)$ of the local modes so that modes can be grouped flexibly for GPR evaluation, such as grouping all vibrational modes belonging to the same molecule in the vibrational polariton systems studied in the next section. The local LDOSs also yield the projected LDOS for any subset $Q \subseteq P$ via $\rho(\omega; Q) = \sum_{i \in Q} \rho_i(\omega)$, enabling multiple projected LDOSs and GPRs to be extracted from the same run.

To eliminate the positive stochastic bias introduced by squaring a single noisy LDOS estimate, we split the $N_v$ probes into two independent sets of $N_v/2$ probes and estimate the squared local LDOS as the product of the two resulting estimates. Although this product is unbiased for the squared LDOS, finite-sample fluctuations can produce an anomalously small or even negative GPR denominator in regions of negligible spectral weight; consequently, the resulting GPR estimates need not strictly obey the exact participation bounds, and regions of negligible spectral weight should be filtered out.

The main additional cost of the GPR calculation relative to the projected LDOS is the memory required to store local spectral data. Retaining all local moments requires $\mathcal{O}(M |P|)$ memory, while storing all reconstructed LDOSs on a grid of $n_\omega$ frequencies requires $\mathcal{O}(n_\omega |P|)$ memory, in addition to the recurrence vectors. Although this storage grows linearly with $|P|$ for fixed spectral resolution, the prefactor can be substantial for large systems. When only the GPR and selected aggregate LDOSs are needed, local spectra can be reconstructed sequentially and accumulated directly into the numerator and denominator sums, avoiding storage of the complete LDOS array.

\begin{figure*}[t]
\begin{minipage}{\linewidth}
\begin{algorithm}[H]
\small
\caption{Symp-KPM for computing the GPR on a partitioned subset of local modes.}
\label{alg:hkpm_gpr}
\begin{algorithmic}[1]
\Require $K, J, M, \eta$ and a positive-frequency grid as in
    Algorithm~\ref{alg:hkpm}; even total number of probes $N_v \geq 2$;
    a partition $\mathcal{G}(P)$ of the local-mode subset $P$
\State Determine the spectral scale $a$ and Jackson coefficients $g_n$
    as in Algorithm~\ref{alg:hkpm}
\For{each independent probe set $b = 1, 2$}
    \State Generate $N_v/2$ Rademacher probes $V^{(b)}$ and compute
        $R^{(b)} \approx K^{1/2} V^{(b)}$
    \For{$n = 0, \ldots, M-1$}
        \State Update the recurrence block for set $b$ as in Algorithm~\ref{alg:hkpm}
        \State For each group $G \in \mathcal{G}(P)$, accumulate
            $\widehat{\mu}_n^{(b)}(G) = \sum_{j \in G} \widehat{\mu}_{nj}^{(b)}$
            using Eq.~\eqref{eq:local_moments} with $N_v/2$ probes
    \EndFor
    \State Reconstruct $\widehat{\rho}^{(b)}(\omega; G)$ for each group
        using Eq.~\eqref{eq:cheb_approx}
\EndFor
\State Accumulate $\widehat{\rho}(\omega; P) = \frac{1}{2}\sum_{G \in \mathcal{G}(P)}
    \left[\widehat{\rho}^{(1)}(\omega; G) + \widehat{\rho}^{(2)}(\omega; G)\right]$
    and $Q(\omega) = \sum_{G \in \mathcal{G}(P)} \widehat{\rho}^{(1)}(\omega; G)\,
    \widehat{\rho}^{(2)}(\omega; G)$
\State \Return $\widehat{\rho}(\omega; P)$ and the GPR estimate
    $\widehat{\rho}(\omega; P)^2 / Q(\omega)$ wherever $Q(\omega) > 0$
\end{algorithmic}
\end{algorithm}
\end{minipage}
\end{figure*}

\begin{figure}
    \centering
    \includegraphics[width=1\linewidth]{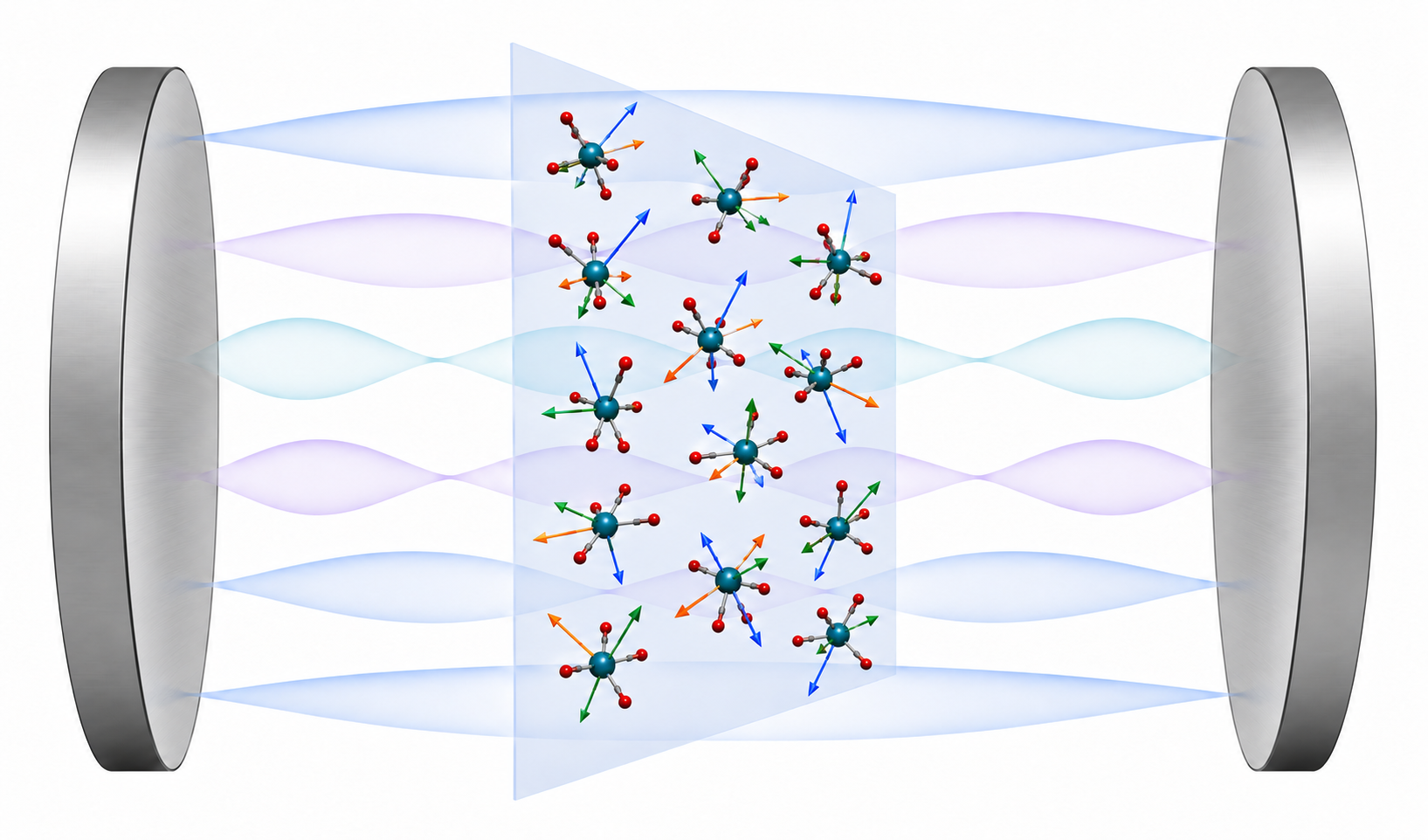}
    \caption{Schematic of the light-matter system considered in this work: a planar ensemble of randomly positioned and oriented \wco{} and \wcco{} molecules located at the midplane ($x = L_x/2$) of a multimode Fabry--P\'erot microcavity, with each molecule carrying three mutually orthogonal infrared-active vibrational transition dipoles. Multiple standing-wave envelopes are drawn schematically to depict coupling to a multimode cavity field; in our model [Eq.~\eqref{eq:cavity_modes}], only the fundamental longitudinal branch ($k_x = \pi/L_x$, which has an antinode at $x = L_x/2$) is retained while the in-plane wavevector $\bs{q}$ varies across cavity modes.}
    \label{fig:cavity_illustration}
\end{figure}

\section{Case study: vibrational polaritons}\label{subsec:example}

\subsection{Model description}

To illustrate Symp-KPM, we apply it to a model inspired by the vibrational polariton system investigated experimentally in Ref.~\cite{xiang2020intermolecular}. The model consists of an equimolar mixture of $\mathrm{W(CO)}_6$ and $\mathrm{W}(^{13}\mathrm{CO})_6$ coupled to a Fabry--P\'erot microcavity (Fig.~\ref{fig:cavity_illustration}). The total Hamiltonian is
\begin{align}
    H = H_F + H_M + H_{FM} + H_{\mathrm{DSE}},
\end{align}
where $H_F$ describes the bare cavity field, $H_M$ describes the molecular vibrations, $H_{FM}$ accounts for light-matter coupling, and $H_{\mathrm{DSE}}$ is the dipole self-energy.

The bare cavity-field Hamiltonian is
\begin{align}
    H_F
    &=
    \frac{1}{2}\sum_{\bs{k},\lambda}
    \left(
        \pi_{\bs{k}\lambda}^{\,2}
        + \omega_{\bs{k}}^2 \phi_{\bs{k}\lambda}^{\,2}
    \right),
    &
    \omega_{\bs{k}}
    &= c\sqrt{k_x^2 + k_y^2 + k_z^2},
\end{align}
where $\phi_{\bs{k}\lambda}$ and $\pi_{\bs{k}\lambda}$ are the canonical field coordinate and conjugate momentum, respectively, $\bs{k}$ specifies the spatial mode, and $\lambda \in \{\mathrm{TE}, \mathrm{TM}\}$ labels the transverse-electric and transverse-magnetic polarizations \cite{hinds1990cavity}. The cavity mirrors are located at $x = 0$ and $x = L_x$. Retaining the lowest longitudinal branch, $k_x = \pi/L_x$, and imposing periodic boundary conditions in the transverse directions yields the set of retained wavevectors
\begin{align}\label{eq:cavity_modes}
    \left\{
        \bs{k}_{m,n}
        =
        \left[
            \frac{\pi}{L_x},
            \frac{2\pi m}{L_y},
            \frac{2\pi n}{L_z}
        \right]^{\mathrm{T}}
        \;\middle|\;
        (m,n) \in \mathbb{Z}^2,\;
        \omega_{\bs{k}_{m,n}} \leq \omega_{\mathrm{cutoff}}
    \right\},
\end{align}
with upper frequency cutoff $\omega_{\mathrm{cutoff}}/(2\pi c) = 5{,}000~\mathrm{cm}^{-1}$. The mirror separation $L_x$ sets the cavity fundamental frequency $\omega_c = \pi c/L_x$, while the transverse dimensions $L_y = L_z$ control the in-plane wavevector spacing and thus the number of retained photonic modes $N_F$ (with $N_q = N_F/2$ distinct wavevectors).

The molecular Hamiltonian is
\begin{align}
    H_M
    =
    \frac{1}{2}\sum_{m=1}^{N_{\mathrm{mol}}}
    \sum_{\epsilon=1}^{3}
    \left(
        \frac{p_{m\epsilon}^{\,2}}{m_{m\epsilon}}
        + m_{m\epsilon}\omega_m^2 q_{m\epsilon}^{\,2}
    \right),
\end{align}
where $N_{\mathrm{mol}}$ is the number of molecules and $m_{m\epsilon} = m_{s(m)}$ is the reduced mass of vibrational mode $\epsilon$ on molecule $m$, set to $m_D = 6.86~\mathrm{amu}$ for \wco{} and $m_A = 7.17~\mathrm{amu}$ for \wcco{}. Each molecule contributes three degenerate vibrational modes with mutually orthogonal transition-dipole directions, and direct intermolecular vibrational coupling is neglected. The bare vibrational frequencies, expressed as spectroscopic wavenumbers $\omega_m^{(0)}/(2\pi c)$, are $1980~\mathrm{cm}^{-1}$ for $\mathrm{W(CO)}_6$ and $1938~\mathrm{cm}^{-1}$ for $\mathrm{W}(^{13}\mathrm{CO})_6$. Static energetic disorder is introduced via
\begin{align}
    \omega_m = \omega_m^{(0)} + \delta\omega_m,
    \qquad
    \frac{\delta\omega_m}{2\pi c}
    \sim \mathcal{N}(0, \sigma^2),
\end{align}
where $\sigma$ is the standard deviation of the frequency shifts. Independent shifts are sampled for each molecule and applied identically to all three of its vibrational modes. In each computation, we scale the lateral cavity dimensions $L_y = L_z$ with system size (with $L_y = L_z \approx 670~\mu\mathrm{m}$ and $L_x \approx 2.58~\mu\mathrm{m}$ for the $N_M = 600{,}000$ ensembles at $\omega_c/(2\pi c) = 1940~\mathrm{cm}^{-1}$) and choose the total number of molecular vibrational modes, $N_M = 3N_{\mathrm{mol}}$, to be approximately equal to $N_F$, maintaining an approximately constant planar molecular density.

All molecules lie in the cavity midplane ($x = L_x/2$), with transverse positions sampled uniformly over the $y$--$z$ plane. The three orthogonal transition-dipole unit vectors $\bs{u}_{m\epsilon}$ on each molecule are rotated jointly by an independent rotation drawn uniformly from $\mathrm{SO}(3)$. Because molecular positions $\bs{R}_m$ and orientations are always randomized, the system retains structural disorder even when $\sigma = 0~\mathrm{cm}^{-1}$.

To write the light-matter interaction compactly, we define
\begin{align}
    \bs{\lambda}_{m\epsilon} = g_{s(m)} \bs{u}_{m\epsilon}, \qquad
    F_{m\epsilon,\bs{k}\lambda} = \bs{\lambda}_{m\epsilon} \cdot \bs{f}_{\bs{k}\lambda}(\bs{R}_m),
\end{align}
where $s(m) \in \{D, A\}$ labels the molecular species ($D$ for \wco{} and $A$ for \wcco{}), $g_{s(m)}$ is the microscopic coupling parameter in the chosen coordinate and mode-normalization convention, and $\bs{f}_{\bs{k}\lambda}(\bs{R})$ is the cavity-mode profile. In our calculations, the collective light-matter coupling scale is set to $\Omega_{\mathrm{LM}}/(2\pi c) = 100~\mathrm{cm}^{-1}$ for each species, with $g_s = \Omega_{\mathrm{LM}}\sqrt{m_s/(3N_s)}$ in atomic units, where $m_s$ is the reduced mass and $3N_s$ is the total number of vibrational modes of species $s$.

In the dipole gauge, the light-matter interaction and dipole self-energy take the form
\begin{align}\label{eq:coupling}
\begin{split}
    H_{FM}
    &=
    \sum_{m,\epsilon}\sum_{\bs{k},\lambda}
    q_{m\epsilon}
    \left[
        \omega_{\bs{k}}
        \operatorname{Im} F_{m\epsilon,\bs{k}\lambda}\,
        \phi_{\bs{k}\lambda}
        +
        \operatorname{Re} F_{m\epsilon,\bs{k}\lambda}\,
        \pi_{\bs{k}\lambda}
    \right],\\
    H_{\mathrm{DSE}}
    &=
    \frac{1}{2}
    \sum_{\bs{k},\lambda}
    \sum_{m,\epsilon}\sum_{m',\epsilon'}
    \operatorname{Re}
    \left[
        F_{m\epsilon,\bs{k}\lambda}
        F_{m'\epsilon',\bs{k}\lambda}^{*}
    \right]
    q_{m\epsilon} q_{m'\epsilon'}.
\end{split}
\end{align}
The microcavity mode profiles are \cite{hinds1990cavity}
\begin{align}\label{eq:mode_func}
\begin{split}
    \bs{f}_{\bs{k},\mathrm{TE}}(\bs{R})
    &=
    e^{i\bs{q}\cdot\bs{R}}
    \sin(k_x x)\,
    \bs{n}_{\bs{q}} \times \bs{n}_x,\\
    \bs{f}_{\bs{k},\mathrm{TM}}(\bs{R})
    &=
    e^{i\bs{q}\cdot\bs{R}}
    \left[
        \frac{|\bs{q}|}{|\bs{k}|}
        \cos(k_x x)\bs{n}_x
        -
        i\frac{k_x}{|\bs{k}|}
        \sin(k_x x)\bs{n}_{\bs{q}}
    \right],
\end{split}
\end{align}
where $\bs{q} = (0, k_y, k_z)^{\mathrm{T}}$ is the in-plane wavevector, $\bs{n}_{\bs{q}} = \bs{q}/|\bs{q}|$, and $\bs{n}_x$ is the unit vector normal to the mirrors. At $\bs{q} = 0$, the two polarizations are defined using any orthonormal pair of transverse unit vectors in the $y$--$z$ plane.

We evaluate the LDOS and GPR for three mode subsets: the vibrational modes of \wco{} ($P_D$), those of \wcco{} ($P_A$), and the photonic modes ($P_F$). To characterize molecular and photonic participation, we group the local LDOSs by summing over the three vibrational modes of each molecule and over the two polarizations of each cavity wavevector:
\begin{align}
    \rho_m(\omega) &= \sum_{\epsilon=1}^{3} \rho(\omega; \{m\epsilon\}), \\
    \rho_{\bs{k}}(\omega) &= \sum_{\lambda=\mathrm{TE},\mathrm{TM}} \rho(\omega; \{\bs{k}\lambda\}).
\end{align}
The molecular and photonic GPRs are then defined as
\begin{align}\label{eq:gpr_}
\begin{split}
    \mathrm{GPR}(\omega; P_s)
    &=
    \frac{
        \left[\sum_{m \in \mathcal{M}_s} \rho_m(\omega)\right]^2
    }{
        \sum_{m \in \mathcal{M}_s} \rho_m^2(\omega)
    }, \qquad s \in \{D, A\}, \\
    \mathrm{GPR}(\omega; P_F)
    &=
    \frac{
        \left[\sum_{\bs{k}} \rho_{\bs{k}}(\omega)\right]^2
    }{
        \sum_{\bs{k}} \rho_{\bs{k}}^2(\omega)
    },
\end{split}
\end{align}
where $\mathcal{M}_s$ is the set of molecules belonging to species $s$. The partition $\mathcal{G}(P)$ in Algorithm~\ref{alg:hkpm_gpr} therefore consists of three-mode groups for individual molecules and two-polarization groups for individual wavevectors. Accordingly, $\mathrm{GPR}(\omega; P_s)$ measures how vibrational spectral weight is distributed among molecules of species $s$, whereas $\mathrm{GPR}(\omega; P_F)$ measures how photonic spectral weight is distributed among cavity wavevectors.

Finally, we filter out unreliable GPR values in regions of vanishing LDOS or near the bare vibrational frequencies, where the spectrum is densely crowded with dark states (Sec.~\ref{subsec:PR}). Retained frequencies $\omega \in \mathcal{F}_s$ satisfy both criteria:
\begin{itemize}
    \item $\rho(\omega; P_F) \geq 10^{-4} N_q$ and $\rho(\omega; P_s) \geq 10^{-4} N_s$, where $N_q$ is the number of cavity wavevectors and $N_s = N_{\mathrm{mol}}/2$ is the number of molecules of species $s$;
    \item $|\omega - \omega_A| > \Delta_{\mathrm{excl}}$ and $|\omega - \omega_D| > \Delta_{\mathrm{excl}}$, where $\omega_A/(2\pi c) = 1938~\mathrm{cm}^{-1}$, $\omega_D/(2\pi c) = 1980~\mathrm{cm}^{-1}$, and $\Delta_{\mathrm{excl}}/(2\pi c) = \sigma + 5~\mathrm{cm}^{-1}$.
\end{itemize}
The filtered GPR is then reported as
\begin{align}\label{eq:filter}
    \mathrm{GPR}_{\mathrm{f}}(\omega; P)
    =
    \begin{cases}
        \mathrm{GPR}(\omega; P), & \omega \in \mathcal{F}_s,\\
        \text{not reported}, & \text{otherwise},
    \end{cases}
\end{align}
where $P \in \{P_F, P_D, P_A\}$ and $s \in \{D, A\}$ denotes the corresponding molecular species.

\subsection{Optimization of the matrix-vector multiplication}

\begin{table}[t]
    \centering
    \begin{tabular}{|p{0.47\linewidth}|p{0.11\linewidth}|p{0.38\linewidth}|}
    \hline
        Symbol & Shape & Description \\
    \hline
        $\mathcal{K} = [\bs{q}_1, \bs{q}_1, \ldots, \bs{q}_{N_q}, \bs{q}_{N_q}]$
        & $\mathbb{R}^{N_F\times 2}$
        & In-plane wavevectors $\bs{q}_i$ in the $y$--$z$ plane. \\
    \hline
        $\mathcal{E} = [\bs{\epsilon}_{1}^{\mathrm{TE}}, \bs{\epsilon}_{1}^{\mathrm{TM}}, \ldots,
        \bs{\epsilon}_{N_q}^{\mathrm{TE}}, \bs{\epsilon}_{N_q}^{\mathrm{TM}}]$
        & $\mathbb{C}^{N_F\times 3}$
        & Products of the mode polarization vectors and the $x$-direction mode profile; see Eq.~\eqref{eq:gen_field_mode}. \\
    \hline
        $\Omega = [\omega_1, \omega_1, \ldots, \omega_{N_q}, \omega_{N_q}]$
        & $\mathbb{R}^{N_F}$
        & Frequencies associated with the field modes. \\
    \hline
        $\mathcal{R} = [\bs{R}_{1}, \bs{R}_{1}, \bs{R}_{1}, \ldots, \bs{R}_{N_{\mathrm{mol}}}]$
        & $\mathbb{R}^{N_M \times 2}$
        & Molecular positions projected onto the $y$--$z$ plane (repeated three times per molecule). \\
    \hline
        $\mathcal{U} = [\bs{\lambda}_{11}, \bs{\lambda}_{12}, \bs{\lambda}_{13}, \ldots, \bs{\lambda}_{N_{\mathrm{mol}},3}]$
        & $\mathbb{R}^{N_M\times 3}$
        & Molecular transition-dipole vectors scaled by the coupling strength. \\
    \hline
    \end{tabular}
    \caption{Input arrays used in Algorithm~\ref{alg:Kv}. Here, $N_{\mathrm{mol}}$ and $N_q$ are the numbers of molecules and cavity wavevectors, respectively, $N_M = 3N_{\mathrm{mol}}$ is the number of molecular vibrational modes, and $N_F = 2N_q$ is the number of photonic modes counting both TE and TM polarizations.}
    \label{tab:input_arrays}
\end{table}

\begin{figure}[t]
\begin{minipage}{\linewidth}
\begin{algorithm}[H]
\caption{Efficient evaluation of the matrix-vector product $K\bs{v}$.}
\label{alg:Kv}
\begin{algorithmic}[1]
    \Require Diagonal blocks $P, Q, \Phi, \Pi$; arrays $\mathcal{K}, \mathcal{E}, \Omega, \mathcal{R}, \mathcal{U}$ (Table~\ref{tab:input_arrays}); vector $\bs{v} = \bs{v}_1 \oplus \bs{v}_2 \oplus \bs{v}_3 \oplus \bs{v}_4$, where $\bs{v}_1, \bs{v}_3 \in \mathbb{C}^{N_M}$ and $\bs{v}_2, \bs{v}_4 \in \mathbb{C}^{N_F}$

    \Procedure{NUFFT}{$\bs{x} \in \mathbb{R}^{N_1 \times 2}$, $\bs{c} \in \mathbb{C}^{N_1}$, $\bs{s} \in \mathbb{R}^{N_2 \times 2}$}
        \State Initialize $\bs{f} \gets \{0\}^{N_2}$
        \For{$k = 1$ to $N_2$}
            \State $\bs{f}[k] \gets \sum_{j=1}^{N_1} \bs{c}[j]
            \exp\!\left\{i\left(\bs{s}[k,1]\bs{x}[j,1] + \bs{s}[k,2]\bs{x}[j,2]\right)\right\}$
        \EndFor
        \State \Return $\bs{f}$
    \EndProcedure

    \Procedure{Apply$A$}{$\bs{v} \in \mathbb{R}^{N_M}$}
        \State Initialize $\bs{w} \gets \{0\}^{N_F}$
        \For{$i = 1, 2, 3$} \Comment{Cartesian components}
            \State $\bs{w} \gets \bs{w}
            + \Call{NUFFT}{\mathcal{R}, \bs{v} \odot \mathcal{U}[:,i], \mathcal{K}}
            \odot \mathcal{E}[:,i]$
        \EndFor
        \State \Return $\Omega \odot \mathrm{Im}(\bs{w})$
    \EndProcedure

    \Procedure{Apply$B$}{$\bs{v} \in \mathbb{R}^{N_M}$}
        \State Initialize $\bs{w} \gets \{0\}^{N_F}$
        \For{$i = 1, 2, 3$}
            \State $\bs{w} \gets \bs{w}
            + \Call{NUFFT}{\mathcal{R}, \bs{v} \odot \mathcal{U}[:,i], \mathcal{K}}
            \odot \mathcal{E}[:,i]$
        \EndFor
        \State \Return $\mathrm{Re}(\bs{w})$
    \EndProcedure

    \Procedure{Apply$A^{\mathrm{T}}$}{$\bs{v} \in \mathbb{R}^{N_F}$}
        \State Initialize $\bs{w} \gets \{0\}^{N_M}$
        \For{$i = 1, 2, 3$}
            \State $\bs{w} \gets \bs{w}
            + \Call{NUFFT}{\mathcal{K},
            \bs{v} \odot \Omega \odot \mathcal{E}[:,i], \mathcal{R}}
            \odot \mathcal{U}[:,i]$
        \EndFor
        \State \Return $\mathrm{Im}(\bs{w})$
    \EndProcedure

    \Procedure{Apply$B^{\mathrm{T}}$}{$\bs{v} \in \mathbb{R}^{N_F}$}
        \State Initialize $\bs{w} \gets \{0\}^{N_M}$
        \For{$i = 1, 2, 3$}
            \State $\bs{w} \gets \bs{w}
            + \Call{NUFFT}{\mathcal{K},
            \bs{v} \odot \mathcal{E}[:,i], \mathcal{R}}
            \odot \mathcal{U}[:,i]$
        \EndFor
        \State \Return $\mathrm{Re}(\bs{w})$
    \EndProcedure

    \State $\bs{a} \gets
    \Call{Apply$A$}{\mathrm{Re}(\bs{v}_1)}
    + i\Call{Apply$A$}{\mathrm{Im}(\bs{v}_1)}$

    \State $\bs{b} \gets
    \Call{Apply$B$}{\mathrm{Re}(\bs{v}_1)}
    + i\Call{Apply$B$}{\mathrm{Im}(\bs{v}_1)}$

    \State $\bs{t}_A \gets \Omega^{-2} \odot \bs{a} + \bs{v}_2$

    \State $\bs{a}' \gets
    \Call{Apply$A^{\mathrm{T}}$}{\mathrm{Re}(\bs{t}_A)}
    + i\Call{Apply$A^{\mathrm{T}}$}{\mathrm{Im}(\bs{t}_A)}$

    \State $\bs{t}_B \gets \bs{b} + \bs{v}_4$

    \State $\bs{b}' \gets
    \Call{Apply$B^{\mathrm{T}}$}{\mathrm{Re}(\bs{t}_B)}
    + i\Call{Apply$B^{\mathrm{T}}$}{\mathrm{Im}(\bs{t}_B)}$

    \State $\bs{w}_1 \gets Q\bs{v}_1 + \bs{a}' + \bs{b}'$
    \State $\bs{w}_2 \gets \bs{a} + \Phi\bs{v}_2$
    \State $\bs{w}_3 \gets P\bs{v}_3$
    \State $\bs{w}_4 \gets \bs{b} + \Pi\bs{v}_4$
    \State \Return $\bs{w}_1 \oplus \bs{w}_2 \oplus \bs{w}_3 \oplus \bs{w}_4$
\end{algorithmic}
\end{algorithm}
\end{minipage}
\end{figure}

As discussed in Sec.~\ref{subsec:kpm}, the computational cost of Symp-KPM is dominated by repeated matrix-vector products $K\bs{v}$. Extending Symp-KPM to large polaritonic systems therefore requires evaluating $K\bs{v}$ without explicitly forming the dense light-matter coupling blocks. To achieve this, we exploit the Fourier structure of the light-matter interaction (Eqs.~\eqref{eq:coupling} and \eqref{eq:mode_func}) using the nonuniform fast Fourier transform (NUFFT) \cite{shih2021cufinufft}.

Ordering the canonical variables as $(q, \phi, p, \pi)$, the pseudo-Hessian matrix $K$ takes the block form
\begin{align}\label{eq:K_blocks}
    K = \left[
    \begin{array}{c | cccc}
        & q_{m\epsilon} & \phi_{\bs{k}\lambda} & p_{m\epsilon} & \pi_{\bs{k}\lambda}
        \\
        \hline
        q_{m\epsilon} & Q + D & A^{\mathrm{T}} & 0 & B^{\mathrm{T}}
        \\
        \phi_{\bs{k}\lambda} & A & \Phi & 0 & 0
        \\
        p_{m\epsilon} & 0 & 0 & P & 0
        \\
        \pi_{\bs{k}\lambda} & B & 0 & 0 & \Pi
    \end{array}
    \right],
\end{align}
where each block contains the second derivatives of the quadratic Hamiltonian with respect to the corresponding canonical variables, with molecular indices $(m, \epsilon)$ and photonic indices $(\bs{k}, \lambda)$ left implicit. The diagonal blocks $Q, P, \Phi$, and $\Pi$ describe the bare molecular and photonic degrees of freedom, $A$ and $B$ describe the $q$--$\phi$ and $q$--$\pi$ light-matter couplings, respectively, and $D$ originates from the dipole self-energy.

The product $K\bs{v}$ can be evaluated block by block. Because $Q, P, \Phi$, and $\Pi$ are diagonal, applying them requires only element-wise multiplication. The primary bottleneck therefore lies in the dense coupling blocks $A$, $B$, and $D$. Explicitly forming and multiplying these matrices would incur memory and computational costs scaling as $\mathcal{O}(N_M N_F + N_M^2)$, which rapidly becomes prohibitive for large $N_M$ and $N_F$.

The structure of the cavity mode profiles allows these dense operations to be avoided. Writing Eq.~\eqref{eq:mode_func} in the general form
\begin{align}\label{eq:gen_field_mode}
\begin{split}
    \bs{f}_{\bs{k}\lambda}(\bs{R})
    &=
    \left[
        \bs{\varepsilon}^1_{\bs{k}\lambda}\sin(k_x R_x)
        +
        \bs{\varepsilon}^2_{\bs{k}\lambda}\cos(k_x R_x)
    \right]
    e^{i k_y R_y} e^{i k_z R_z}
    \\
    &=
    \bs{\epsilon}_{\bs{k}\lambda}
    e^{i \bs{q} \cdot \bs{R}_{\parallel}},
\end{split}
\end{align}
and noting that all molecules lie in the midplane $R_x = L_x/2$ with a single retained $k_x$, we can absorb the $x$-direction mode profile and polarization into the vector $\bs{\epsilon}_{\bs{k}\lambda}$. Because the in-plane molecular coordinates $\bs{R}_{\parallel} = (R_y, R_z)^{\mathrm{T}}$ are nonuniformly distributed, the remaining phase factor $e^{i\bs{q} \cdot \bs{R}_{\parallel}}$ has precisely the form of a nonuniform discrete Fourier transform. Consequently, multiplications by $A$, $B$, and their transposes can be evaluated directly via NUFFTs.

Algorithm~\ref{alg:Kv} summarizes the matrix-free evaluation of $K\bs{v}$, with the required input arrays listed in Table~\ref{tab:input_arrays}. The subroutine \Call{NUFFT}{$\bs{x}, \bs{c}, \bs{s}$} defines the transform convention, while \Call{Apply$A$}{$\bs{v}$}, \Call{Apply$B$}{$\bs{v}$}, \Call{Apply$A^{\mathrm{T}}$}{$\bs{v}$}, and \Call{Apply$B^{\mathrm{T}}$}{$\bs{v}$} apply the coupling blocks without forming them explicitly. In practice, we evaluate these transforms using the Flatiron Institute Nonuniform Fast Fourier Transform (FINUFFT) library \cite{barnett2019parallel, barnett2021aliasing} and its GPU implementation, cuFINUFFT \cite{shih2021cufinufft}.

The DSE block $D$ is also applied without explicit construction. From Eq.~\eqref{eq:coupling},
\begin{align}
    D = A^{\mathrm{T}} \operatorname{diag}(\Omega^{-2}) A + B^{\mathrm{T}} B,
\end{align}
which allows the first block of $K\bs{v}$ to be factored as
\begin{align}
\begin{split}
    &(Q + D)\bs{v}_1 + A^{\mathrm{T}}\bs{v}_2 + B^{\mathrm{T}}\bs{v}_4 \\
    &\quad = Q\bs{v}_1
    + A^{\mathrm{T}}\left[\operatorname{diag}(\Omega^{-2}) A\bs{v}_1 + \bs{v}_2\right]
    + B^{\mathrm{T}}\left(B\bs{v}_1 + \bs{v}_4\right).
\end{split}
\end{align}
The intermediate vectors $A\bs{v}_1$ and $B\bs{v}_1$ are therefore reused for both the DSE contribution and the off-diagonal coupling blocks, avoiding redundant transforms.

For a real-valued input vector, Algorithm~\ref{alg:Kv} evaluates six 2D NUFFTs from molecular coordinates to cavity wavevectors and six 2D NUFFTs in the reverse direction, corresponding to the three Cartesian components required for $A$, $B$, $A^{\mathrm{T}}$, and $B^{\mathrm{T}}$. For a complex input vector, the real and imaginary parts are transformed separately. This matrix-free formulation offers two key advantages over explicit matrix construction: no dense two-dimensional coupling matrices are stored (only the one-dimensional arrays in Table~\ref{tab:input_arrays}), and the computational cost inherits the quasi-linear scaling of the NUFFT with respect to the numbers of molecular and photonic modes.

\section{Results and Discussion}

\begin{figure}[t]
    \centering
    \includegraphics[width=1\linewidth]{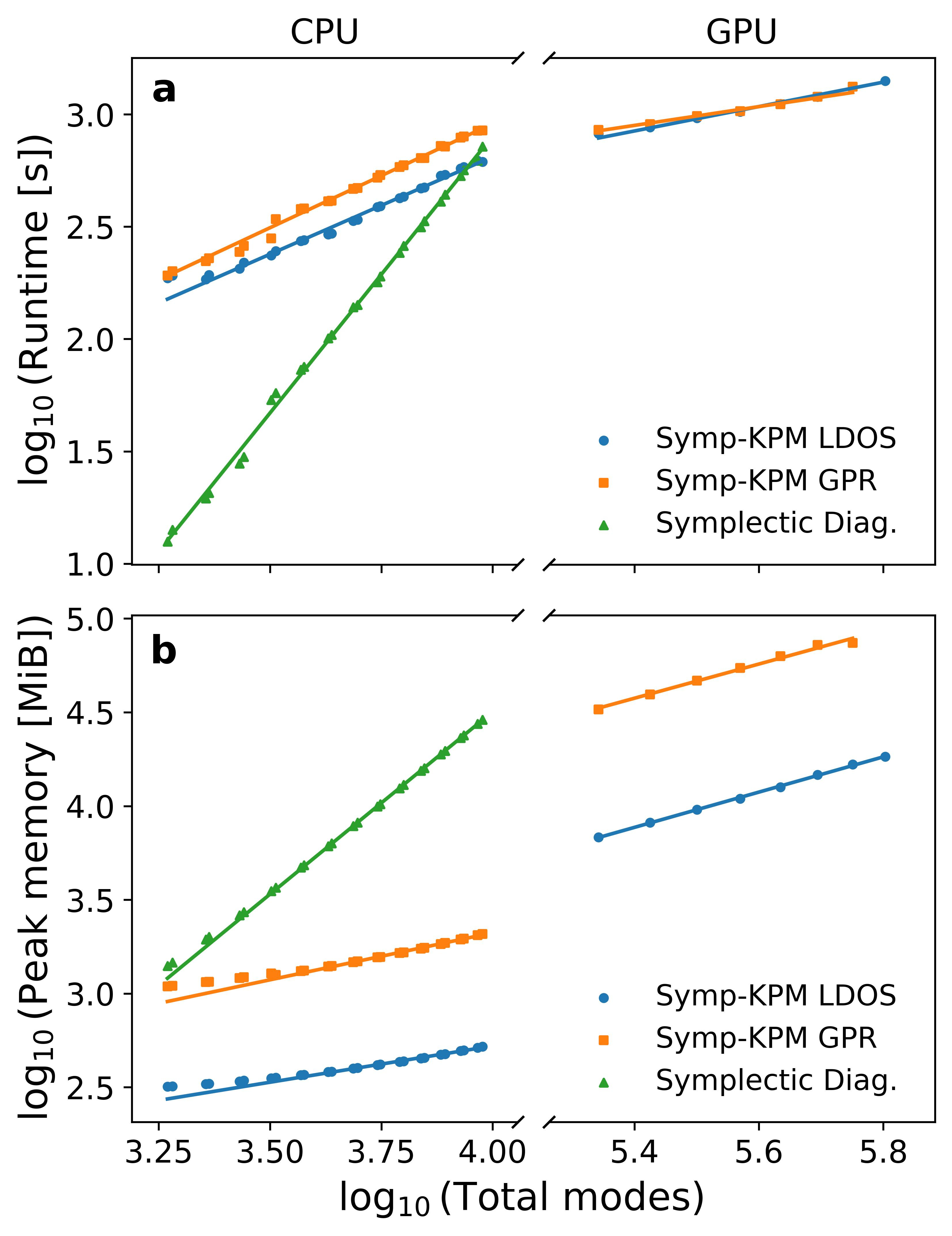}
    \caption{Wall-clock runtime (a) and peak memory usage (b) for Symp-KPM calculations of the LDOS and GPR, compared with direct symplectic diagonalization, as functions of the total number of vibrational and photonic modes. Both axes use base-10 logarithms. The left and right panels show CPU and NVIDIA A100 80~GB GPU results, respectively; solid lines indicate power-law fits. The fitted runtime exponents are approximately $2.48$ for symplectic diagonalization, $0.9$ for CPU Symp-KPM, and $0.5$ for GPU Symp-KPM. The corresponding memory exponents are approximately $2$, $0.5$, and $1$. Over the tested size ranges, Symp-KPM exhibits substantially slower growth in both runtime and memory usage than direct diagonalization, with approximately linear memory scaling on the GPU.}
    \label{fig:runtime}
\end{figure}

\begin{figure*}[t]
    \centering
    \includegraphics[width=0.9\linewidth]{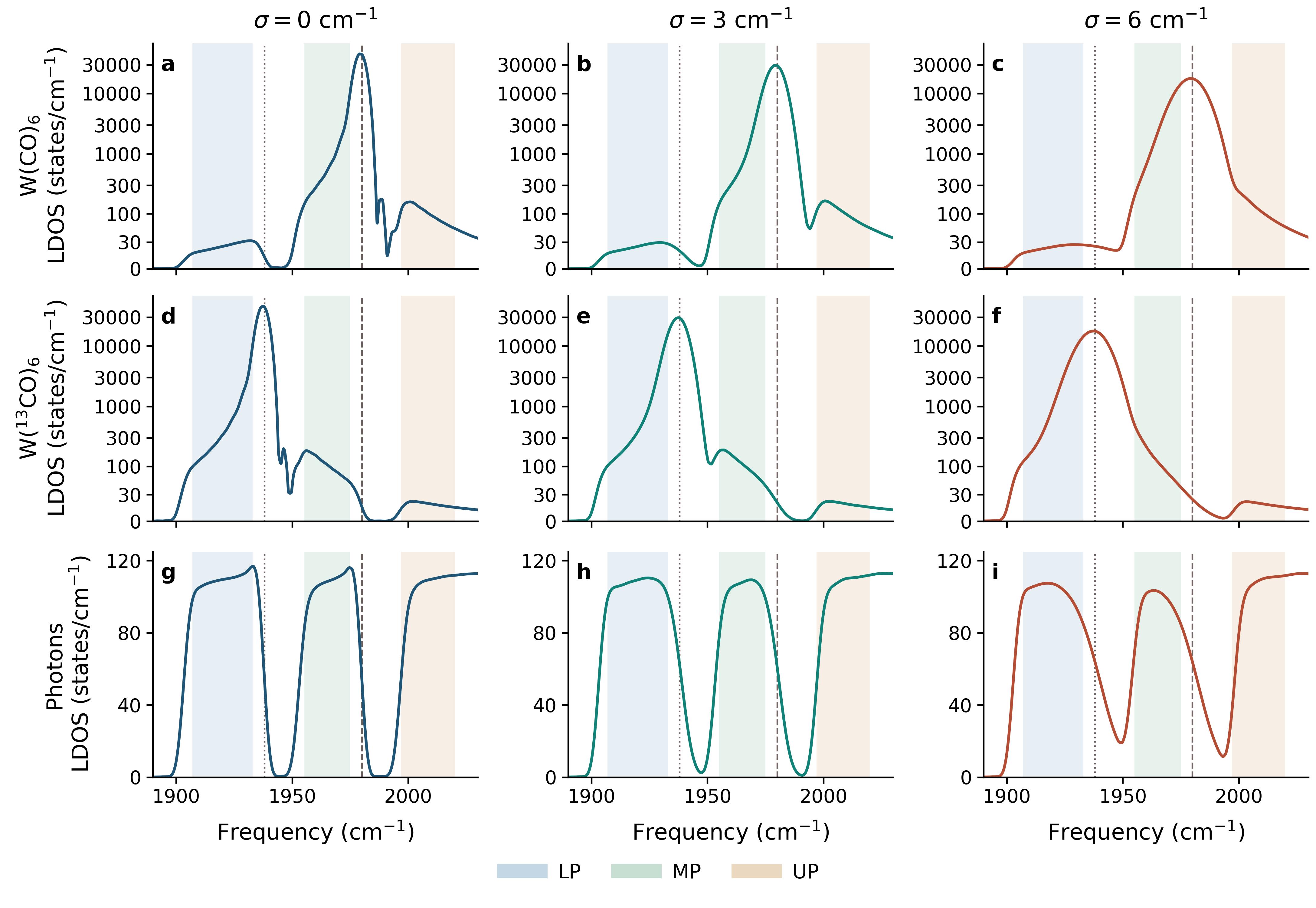}
    \caption{Species-resolved vibrational LDOSs of \wco{} (a--c) and \wcco{} (d--f), and photonic LDOSs (g--i), for systems without energetic disorder (left column, $\sigma = 0$) and with energetic disorder (middle column, $\sigma = 3~\mathrm{cm}^{-1}$; right column, $\sigma = 6~\mathrm{cm}^{-1}$). The molecular LDOS is shown on an inverse hyperbolic sine ($\operatorname{arsinh}$) scale. The cavity fundamental frequency is $\omega_c/(2\pi c) = 1940~\mathrm{cm}^{-1}$, close to resonance with the \wcco{} vibrational mode. Each system contains $600{,}000$ vibrational modes, equally divided between the two molecular species, and approximately $600{,}000$ photonic modes.}
    \label{fig:ldos}
\end{figure*}

\subsection{Performance and validation}

All Symp-KPM calculations use a FINUFFT tolerance of $\epsilon_{\mathrm{NUFFT}} = 10^{-3}$ and $M = 7{,}000$ Chebyshev moments. For the runtime and memory benchmarks in this section, we use $N_v = 16$ stochastic probe vectors; for GPR calculations throughout this work, we split these into two independent sets of $N_v/2$ vectors. Additional numerical implementation parameters, benchmark specifications, and convergence tests are provided in the Supporting Information, which confirms that tightening the NUFFT tolerance or increasing the number of probe vectors produces no significant changes in the computed observables. The chosen expansion order $M$ balances computational cost against spectral resolution for the qualitative analyses presented here, whereas quantitative applications may require tighter tolerances and further calibration.

Figure~\ref{fig:runtime} compares the wall-clock runtime and peak memory usage of Symp-KPM and direct symplectic diagonalization as functions of the total number of vibrational and photonic modes. Symp-KPM exhibits substantially slower growth in both runtime and memory. Its LDOS and GPR calculations have comparable runtimes, although GPR evaluation requires more memory. GPU acceleration further extends the accessible system size, allowing much larger systems to be treated within runtimes comparable to those of the largest CPU calculations (Fig.~\ref{fig:runtime}a).

Power-law fits to the CPU runtimes yield exponents of approximately $2.5$ for direct symplectic diagonalization and $0.9$ for both Symp-KPM calculations. Direct symplectic diagonalization relies on dense matrix operations, including Schur decomposition, with cubic asymptotic cost \cite{golub2013matrix}. In Symp-KPM, the dominant operation is the repeated matrix-vector product $K\bs{v}$, which our NUFFT-based implementation evaluates at a cost of \cite{shih2021cufinufft, barnett2019parallel, barnett2021aliasing}
\begin{align}
    \mathcal{O}\left(N_F \log N_F + N_M \log N_M\right),
\end{align}
where $N_F$ and $N_M$ denote the numbers of photonic and vibrational modes, respectively. All remaining operations in Algorithms~\ref{alg:hkpm} and \ref{alg:hkpm_gpr} scale linearly with system size at fixed spectral resolution, giving Symp-KPM quasi-linear computational scaling overall. The GPU runtime fit yields a sublinear apparent exponent of approximately $0.5$, which is a finite-size effect: at smaller system sizes, fixed GPU overhead and incomplete device saturation flatten the runtime curve, whereas the true quasi-linear scaling emerges only once the GPU is fully utilized.

The memory benchmarks highlight a second advantage of our matrix-free formulation (Fig.~\ref{fig:runtime}b). Whereas direct symplectic diagonalization requires quadratic storage for dense matrices, Symp-KPM stores only the one-dimensional parameter arrays in Table~\ref{tab:input_arrays} and a fixed number of recurrence vectors, resulting in linear memory scaling with system size for fixed $N_v$ and $M$. The GPU measurements follow this linear scaling closely, while the CPU fit yields a smaller exponent of approximately $0.4\text{--}0.5$, reflecting size-independent memory overhead over the smaller tested range.

The GPR calculation carries a larger memory prefactor because it stores the local spectral weights associated with the molecular or photonic mode groups in Eqs.~\eqref{eq:gpr} and \eqref{eq:gpr_}. When storing these weights for the entire system exceeds available memory, they can be evaluated in batches, which also enables parallel execution across multiple GPUs. Using two NVIDIA A100 GPUs (80~GB each), we computed the GPR for $600{,}000$ vibrational modes coupled to approximately $600{,}000$ photonic modes in about 35 minutes. By contrast, projected LDOS calculations scale to significantly larger systems: photonic and species-resolved molecular LDOSs for roughly $1.5$ million vibrational modes coupled to $1.5$ million photonic modes were computed on a single NVIDIA A100 GPU in about 2 hours (see Supporting Information).

In the Supporting Information, we validate Symp-KPM against direct symplectic diagonalization on a smaller system. The LDOSs obtained with the two methods agree closely, and the GPRs also agree well except in low-LDOS regions where stochastic fluctuations degrade the Symp-KPM estimates. Furthermore, the Symp-KPM GPR reproduces the qualitative trends of the mode-resolved PR across most of the polaritonic spectrum, with larger deviations as expected near band edges and dense dark-state manifolds.

\begin{figure*}[t]
    \centering
    \includegraphics[width=0.9\linewidth]{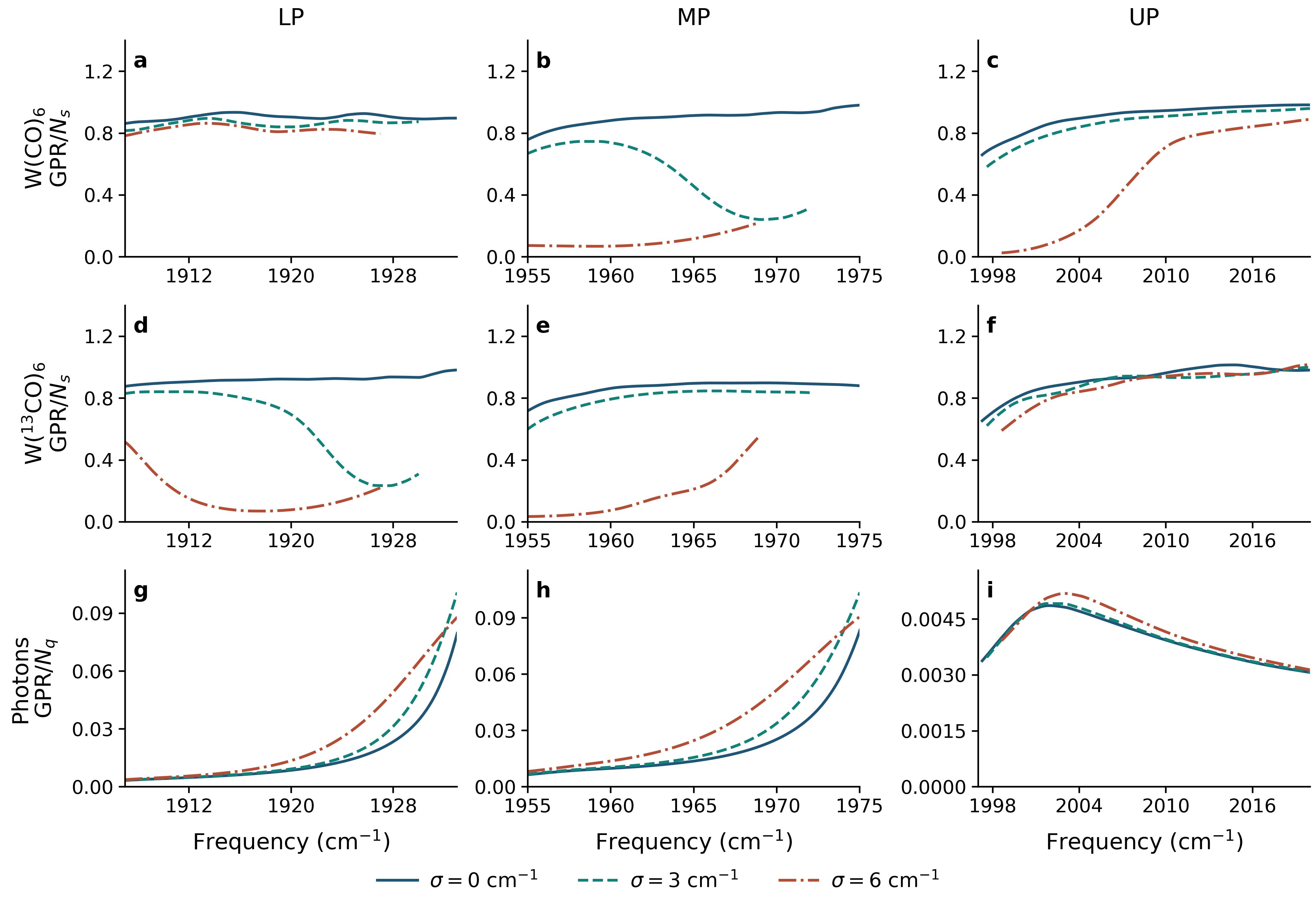}
    \caption{Normalized species-resolved vibrational GPRs ($\mathrm{GPR}/N_s$) of \wco{} (a--c) and \wcco{} (d--f), and normalized photonic GPRs ($\mathrm{GPR}/N_q$) (g--i), for the lower-polariton band (left column), middle-polariton band (middle column), and upper-polariton band (right column), where $N_s$ and $N_q$ denote the number of molecules of each species and the number of cavity wavevectors, respectively. Note that the $y$-axis scale in panel (i) differs from those in panels (g) and (h). See the caption of Fig.~\ref{fig:ldos} for the system size.}
    \label{fig:gpr}
\end{figure*}

\begin{figure*}[t]
    \centering
    \includegraphics[width=0.9\linewidth]{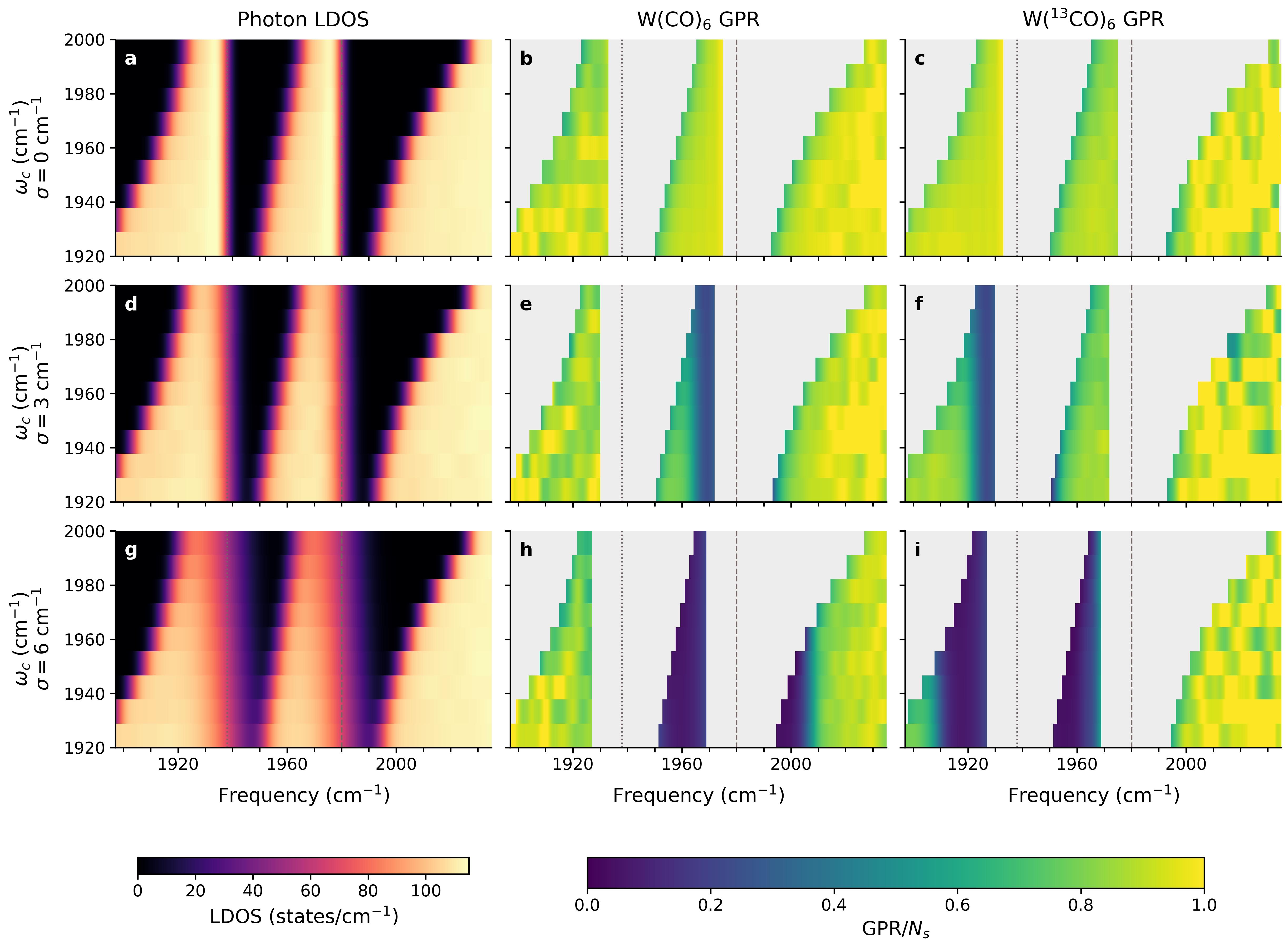}
    \caption{Heatmaps of the photonic local density of states (LDOS) and normalized species-resolved vibrational generalized participation ratios ($\mathrm{GPR}/N_s$) as functions of spectral frequency and cavity fundamental frequency $\omega_c$, calculated for systems containing $600{,}000$ vibrational modes ($N_s = 10^5$ molecules per species) and approximately $600{,}000$ photonic modes. The left column shows the photonic LDOS, while the middle and right columns show $\mathrm{GPR}/N_s$ projected onto \wco{} and \wcco{}, respectively. Rows correspond to systems without energetic disorder [panels (a--c), $\sigma = 0~\mathrm{cm}^{-1}$] and with energetic disorder of $\sigma = 3~\mathrm{cm}^{-1}$ [panels (d--f)] and $\sigma = 6~\mathrm{cm}^{-1}$ [panels (g--i)]. The $\mathrm{GPR}/N_s$ color scale in the middle and right columns is capped at unity, corresponding to the maximum vibrational GPR of $N_s$. Gray regions denote filtered-out values.}
    \label{fig:main_result}
\end{figure*}

\subsection{Polaritonic spectra and delocalization under energetic disorder}\label{sec:result_B}

Figures~\ref{fig:ldos} and \ref{fig:gpr} present the species-resolved vibrational and photonic LDOSs and GPRs for a cavity with fundamental frequency $\omega_c/(2\pi c) = 1940~\mathrm{cm}^{-1}$. We compare ensembles with energetic-disorder strengths of $\sigma = 0$, $3$, and $6~\mathrm{cm}^{-1}$. Each system contains $600{,}000$ vibrational modes, equally divided between the two molecular species, and $599{,}474$ photonic modes generated according to Eq.~\eqref{eq:cavity_modes}, corresponding to a pseudo-Hessian of dimension $2(N_M + N_F) \approx 2.4 \times 10^6$. All results in this section are computed using $N_v = 64$ stochastic probe vectors.

The polaritonic band structure is readily identified from the vibrational and photonic LDOSs of systems without energetic disorder (left column of Fig.~\ref{fig:ldos}). These systems still retain structural disorder through random molecular positions and dipole orientations, which introduce variations in light-matter coupling strengths. Light-matter coupling produces three bands of hybrid states: below the bare \wcco{} vibrational frequency, between the \wcco{} and \wco{} frequencies, and above the \wco{} frequency. These correspond to the lower-polariton (LP), middle-polariton (MP), and upper-polariton (UP) bands \cite{xiang2020intermolecular}, respectively, as labeled in Fig.~\ref{fig:ldos}. The bands are separated by regions with vanishing spectral density, known as polaritonic stop gaps \cite{suyabatmaz2025polaritonic, hopfield1958theory, agranovich1960dispersion}. The photonic LDOS is nearly uniform across each band, with enhanced weight immediately below the bare vibrational frequencies. In contrast, the vibrational LDOS is distributed unevenly across the three bands, with greater weight in the bands adjacent to each species' bare vibrational frequency (for example, the MP and UP bands for \wco{}). Intense peaks near the bare molecular frequencies reflect the accumulation of uncoupled and weakly coupled dark states, commonly referred to as the molecular reservoir.

Introducing energetic disorder in addition to structural disorder (middle and right columns of Fig.~\ref{fig:ldos}) broadens both the reservoir peaks and the polaritonic features in the vibrational LDOS, narrowing the separation between polaritonic bands. A corresponding change appears in the photonic LDOS: energetic disorder suppresses photonic weight near the high-frequency edges of the polaritonic bands adjacent to the bare vibrational frequencies, and this suppression grows stronger and extends over a wider frequency range as $\sigma$ increases. Physically, disorder broadens the molecular frequency distribution into spectral overlap with the polaritonic bands, allowing mixing that redistributes photonic weight across frequencies and flattens the photonic LDOS \cite{agranovich1960dispersion, agranovich2003cavity}.

Figure~\ref{fig:gpr} reports the GPR for the same ensembles. For systems without energetic disorder ($\sigma = 0~\mathrm{cm}^{-1}$), Figs.~\ref{fig:gpr}a--f show that the polaritonic bands exhibit strong vibrational delocalization throughout the LP, MP, and UP bands, with GPR values ranging from $90\%$ up to the theoretical limit of $100\%$ of each species' population. This behavior is consistent with the large, uniform photonic weight across the polaritonic bands in Fig.~\ref{fig:ldos}g. Figures~\ref{fig:gpr}g--i show the corresponding photonic GPR, which measures how broadly normal modes are distributed across cavity wavevectors. A high photonic GPR indicates broad participation in $k$-space and, consequently, stronger real-space localization. Across most of the spectrum, the photonic GPR remains low, confirming that the polaritonic states and bare cavity modes are localized in $k$-space and spatially extended; it rises as $\omega$ approaches the reservoir band, reflecting enhanced disorder-induced scattering and photonic mixing \cite{agranovich2003cavity, litinskaya2006loss, suyabatmaz2023vibrational}.

Adding energetic disorder (dashed green and dash-dotted red curves in Fig.~\ref{fig:gpr}) substantially suppresses the vibrational GPR, with the suppression growing stronger and broader in frequency as $\sigma$ increases. For each species, this suppression occurs in the polaritonic bands immediately adjacent to its bare vibrational frequency: the UP and MP bands for \wco{}, and the MP and LP bands for \wcco{}. The degree of localization within a polaritonic band thus correlates directly with its spectral overlap with the disorder-broadened vibrational distribution. By contrast, bands with negligible overlap retain strong delocalization, as seen in the UP band for \wcco{} and the LP band for \wco{}. This trend mirrors the disorder-induced broadening of the photonic LDOS: energetic disorder shifts molecular modes into adjacent polaritonic bands, where hybridization redistributes photonic character over a wider frequency range and suppresses polaritonic delocalization.

The photonic GPR in Figs.~\ref{fig:gpr}g--i provides complementary evidence of disorder-induced localization while also showing that photonic delocalization is more robust than vibrational delocalization, particularly at larger $\sigma$. Near the reservoir frequencies, elevated photonic GPR values span a wider frequency interval as energetic disorder increases, indicating broader mixing across cavity wavevectors and increased real-space localization.

\subsection{Interplay of cavity detuning and energetic disorder}

To quantify how cavity length modifies the polaritonic spectrum, we scan $\omega_c/(2\pi c)$ from $1920$ to $2000~\mathrm{cm}^{-1}$ for ensembles of $600{,}000$ vibrational modes and $594{,}338\text{--}601{,}338$ photonic modes using $N_v = 16$ probe vectors. Figure~\ref{fig:main_result} displays the resulting photonic LDOS and vibrational GPR heatmaps for $\sigma = 0$, $3$, and $6~\mathrm{cm}^{-1}$, with the remaining vibrational LDOS and photonic GPR heatmaps provided in the Supporting Information. 

The photonic LDOS heatmaps in the left column of Fig.~\ref{fig:main_result} show how the polaritonic bands shift with $\omega_c$. Across all disorder strengths, red-shifting the cavity shifts these bands toward lower frequencies. In strongly blue-shifted cavities, increasing energetic disorder suppresses the photonic LDOS in the LP and MP bands, consistent with Sec.~\ref{sec:result_B}. As the cavity is red-shifted and the bands extend toward lower frequencies, states with stronger photonic character emerge along their low-frequency edges, pointing to an increase in highly delocalized states that is confirmed by the GPR results below.

Figures~\ref{fig:main_result}b,c show the corresponding vibrational GPRs for \wco{} and \wcco{} in systems without energetic disorder. As expected, the GPR remains high throughout the polaritonic bands, and as red-shifting the cavity extends these bands toward lower frequencies, states in the newly accessible frequency regions also exhibit high GPR values.

Figures~\ref{fig:main_result}e,f,h,i show the corresponding GPR heatmaps for energetic disorder strengths of $\sigma = 3$ and $6~\mathrm{cm}^{-1}$. As discussed in Sec.~\ref{sec:result_B}, energetic disorder introduces regions of enhanced spatial localization that broaden and deepen as $\sigma$ increases from $3$ to $6~\mathrm{cm}^{-1}$, while their frequency intervals remain comparatively insensitive to $\omega_c$. This behavior supports the interpretation that localization is driven by spectral overlap between the disorder-broadened vibrational distributions and the polaritonic bands \cite{agranovich2003cavity,litinskaya2006loss}. In blue-shifted cavities, the narrow \wco{} MP and \wcco{} LP bands overlap substantially with these localized regions, leaving little spectral range with high molecular participation. Red-shifting the cavity extends the polaritonic bands toward lower frequencies, opening wider regions of high GPR dominated by photonic character. The heatmaps thus separate two effects: cavity tuning sets the spectral range of the polaritonic bands, whereas energetic disorder determines where polaritons undergo strong localization.

Overall, our calculations show that red-shifting the cavity expands the frequency range supporting highly delocalized polaritonic states, consistent with prior studies linking longer or red-shifted cavities to enhanced delocalization and molecular participation \cite{ribeiro2022multimode, suyabatmaz2023vibrational}. While these trends are qualitatively consistent with general principles of Anderson localization \cite{anderson1958absence, abrahams1979scaling, evers2008anderson}, here they serve as a physical illustration of Symp-KPM in the weak-disorder regime. More broadly, this scalable framework enables large-scale numerical investigations of polaritonic delocalization in mesoscopic molecular ensembles coupled to large numbers of electromagnetic modes.

\section{Summary and Conclusions}
We have developed the Symplectic Kernel Polynomial Method (Symp-KPM) to compute spectral observables, including projected LDOSs and GPRs, for large quadratic bosonic systems directly via Chebyshev expansion, bypassing the cubic-scaling symplectic eigenproblem. For multimode polaritonic systems, evaluating the required matrix-vector products with a matrix-free, NUFFT-based algorithm yields quasi-linear computational cost and linear memory scaling. Applying this framework to an equimolar mixture of \wco{} and \wcco{} coupled to a planar microcavity, we treated ensembles with millions of vibrational and photonic phase-space variables. The obtained spectra resolve the LP, MP, and UP bands, while a participation analysis shows how cavity length and energetic disorder jointly govern the distribution of molecular and photonic spectral weight.

Beyond vibrational polaritons, Symp-KPM provides a scalable framework for large-scale numerical simulations of quadratic bosonic Hamiltonians. Potential applications include delocalization analyses of disordered condensed-matter systems, such as the rigorous characterization of mobility edges and numerical investigations of Anderson transitions \cite{anderson1958absence, abrahams1979scaling, evers2008anderson}. In addition, the NUFFT-based matrix-vector algorithm can directly accelerate time-dependent simulations of spatially resolved multimode light-matter systems \cite{mondal2025polariton}.

\section*{ACKNOWLEDGEMENT}
R.F.R. acknowledges support from NSF CAREER Award
No.~CHE-2340746 and startup funds provided by Emory University.
\section*{REFERENCES}

\bibliography{REFERENCES}%

@article{bell1970atomic,
  title={Atomic vibrations in vitreous silica},
  author={Bell, RJ and Dean, Paul},
  journal={Discussions of the Faraday society},
  volume={50},
  pages={55--61},
  year={1970},
  publisher={The Royal Society of Chemistry}
}

@article{wegner1980inverse,
  title={Inverse participation ratio in 2+ $\varepsilon$ dimensions},
  author={Wegner, Franz},
  journal={Zeitschrift f{\"u}r Physik B Condensed Matter},
  volume={36},
  number={3},
  pages={209--214},
  year={1980},
  publisher={Springer}
}

@book{novotny2006principles,
  title={Principles of nano-optics},
  author={Novotny, Lukas and Hecht, Bert and others},
  volume={2},
  year={2006},
  publisher={Cambridge university press, New York, US}
}

@article{colpa1978diagonalization,
  title={Diagonalization of the quadratic boson hamiltonian},
  author={Colpa, JHP},
  journal={Physica A: Statistical Mechanics and its Applications},
  volume={93},
  number={3-4},
  pages={327--353},
  year={1978},
  publisher={Elsevier}
}

@article{simon1999congruences,
  title={Congruences and canonical forms for a positive matrix: Application to the Schweinler--Wigner extremum principle},
  author={Simon, R and Chaturvedi, S and Srinivasan, V},
  journal={Journal of Mathematical Physics},
  volume={40},
  number={7},
  pages={3632--3642},
  year={1999},
  publisher={American Institute of Physics}
}

@article{anderson1958absence,
  title={Absence of diffusion in certain random lattices},
  author={Anderson, Philip W and others},
  journal={Physical review},
  volume={109},
  number={5},
  pages={1492--1505},
  year={1958}
}

@article{nagarajan2021chemistry,
  title={Chemistry under vibrational strong coupling},
  author={Nagarajan, Kalaivanan and Thomas, Anoop and Ebbesen, Thomas W},
  journal={Journal of the American Chemical Society},
  volume={143},
  number={41},
  pages={16877--16889},
  year={2021},
  publisher={ACS Publications}
}

@article{ebbesen2016hybrid,
  title={Hybrid light--matter states in a molecular and material science perspective},
  author={Ebbesen, Thomas W},
  journal={Acc. Chem. Res.},
  volume={49},
  number={11},
  pages={2403--2412},
  year={2016},
  publisher={ACS Publications}
}

@article{agranovich1960dispersion,
  title={Dispersion of electromagnetic waves in crystals},
  author={Agranovich, VM},
  journal={Sov. Phys. JETP},
  volume={10},
  pages={307--313},
  year={1960}
}

@article{lidzey1998strong,
  title={Strong exciton--photon coupling in an organic semiconductor microcavity},
  author={Lidzey, David G and Bradley, DDC and Skolnick, MS and Virgili, T and Walker, S and Whittaker, DM},
  journal={Nature},
  volume={395},
  number={6697},
  pages={53--55},
  year={1998},
  publisher={Nature Publishing Group UK London}
}

@article{allard2022disorder,
  title={Disorder-enhanced transport in a chain of lossy dipoles strongly coupled to cavity photons},
  author={Allard, Thomas F and Weick, Guillaume},
  journal={Physical Review B},
  volume={106},
  number={24},
  pages={245424},
  year={2022},
  publisher={APS}
}

@article{barnett2019parallel,
  title={A parallel nonuniform fast {Fourier} transform library based on an ``exponential of semicircle'' kernel},
  author={Barnett, Alexander H and Magland, Jeremy and af Klinteberg, Ludvig},
  journal={SIAM Journal on Scientific Computing},
  volume={41},
  number={5},
  pages={C479--C504},
  year={2019},
  publisher={SIAM}
}

@article{barnett2021aliasing,
  title={Aliasing error of the $\exp(\beta\sqrt{1-z^2})$ kernel in the nonuniform fast {Fourier} transform},
  author={Barnett, Alex H},
  journal={Applied and Computational Harmonic Analysis},
  volume={51},
  pages={1--16},
  year={2021},
  publisher={Elsevier}
}

@article{beltukov2013ioffe,
  title={Ioffe-Regel criterion and diffusion of vibrations in random lattices},
  author={Beltukov, YM and Kozub, VI and Parshin, DA},
  journal={Physical Review B—Condensed Matter and Materials Physics},
  volume={87},
  number={13},
  pages={134203},
  year={2013},
  publisher={APS}
}

@article{litinskaya2008propagation,
  title={Propagation and localization of polaritons in disordered organic microcavities},
  author={Litinskaya, Marina},
  journal={Physics Letters A},
  volume={372},
  number={21},
  pages={3898--3903},
  year={2008},
  publisher={Elsevier}
}

@article{bhuyan2026quantifying,
  title={Quantifying the number of dark, gray, and bright states as a function of the spectral overlap in polaritonic systems},
  author={Bhuyan, Rahul and Sokolovskii, Ilia and Schafer, Clara and Groenhof, Gerrit and Borjesson, Karl},
  journal={Nano Letters},
  volume={26},
  number={22},
  pages={7257--7262},
  year={2026},
  publisher={ACS Publications}
}

@article{bogoliubov1947theory,
  title={On the theory of superfluidity},
  author={Bogoliubov, Nikolai},
  journal={J. Phys},
  volume={11},
  number={1},
  pages={23},
  year={1947}
}

@article{bradbury2024stochastic,
  title={Stochastic methodology shows molecular interactions protect two-dimensional polaritons},
  author={Bradbury, Nadine C and Ribeiro, Raphael F and Caram, Justin R and Neuhauser, Daniel},
  journal={Physical Review B},
  volume={109},
  number={24},
  pages={L241303},
  year={2024},
  publisher={APS}
}

@article{cohn2022vibrational,
  title={Vibrational polaritons in disordered molecular ensembles},
  author={Cohn, Bar and Sufrin, Shmuel and Basu, Arghyadeep and Chuntonov, Lev},
  journal={The Journal of Physical Chemistry Letters},
  volume={13},
  number={35},
  pages={8369},
  year={2022}
}

@article{covaci2010efficient,
  title={Efficient numerical approach to inhomogeneous superconductivity: the Chebyshev-Bogoliubov--de Gennes method},
  author={Covaci, L and Peeters, FM and Berciu, M},
  journal={Physical review letters},
  volume={105},
  number={16},
  pages={167006},
  year={2010},
  publisher={APS}
}

@article{engelhardt2022unusual,
  title={Unusual dynamical properties of disordered polaritons in microcavities},
  author={Engelhardt, Georg and Cao, Jianshu},
  journal={Physical Review B},
  volume={105},
  number={6},
  pages={064205},
  year={2022},
  publisher={APS}
}

@article{agranovich2003cavity,
  title={Cavity polaritons in microcavities containing disordered organic semiconductors},
  author={Agranovich, Vladimir M and Litinskaia, M and Lidzey, David G},
  journal={Physical Review B},
  volume={67},
  number={8},
  pages={085311},
  year={2003},
  publisher={APS}
}

@article{litinskaya2006loss,
  title={Loss of coherence of exciton polaritons in inhomogeneous organic microcavities},
  author={Litinskaya, Marina and Reineker, Peter},
  journal={Physical Review B—Condensed Matter and Materials Physics},
  volume={74},
  number={16},
  pages={165320},
  year={2006},
  publisher={APS}
}

@article{gera2022effects,
  title={Effects of disorder on polaritonic and dark states in a cavity using the disordered Tavis--Cummings model},
  author={Gera, Tarun and Sebastian, KL},
  journal={The Journal of Chemical Physics},
  volume={156},
  number={19},
  year={2022},
  publisher={AIP Publishing}
}

@book{golub2013matrix,
  title={Matrix computations},
  author={Golub, Gene H and Van Loan, Charles F},
  volume={3},
  year={2013},
  publisher={JHU press}
}

@article{guo2021thermal,
  title={Thermal conductivity minimum of graded superlattices due to phonon localization},
  author={Guo, Yangyu and Bescond, Marc and Zhang, Zhongwei and Xiong, Shiyun and Hirakawa, Kazuhiko and Nomura, Masahiro and Volz, Sebastian},
  journal={APL Materials},
  volume={9},
  number={9},
  year={2021},
  publisher={AIP Publishing}
}

@article{hirai2020modulation,
  title = {Modulation of {{Prins}} Cyclization by Vibrational Strong Coupling},
  author = {Hirai, Kenji and Takeda, Rie and Hutchison, James A and {Uji-i}, Hiroshi},
  year = {2020},
  journal = {Angewandte Chemie International Edition},
  volume = {59},
  number = {13},
  pages = {5332--5335},
  publisher = {{Wiley Online Library}}
}

@article{ahn2023,
  author    = {Wonmi Ahn and Johan F. Triana and Felipe Recabal and Felipe Herrera and Blake S. Simpkins},
  title     = {Modification of ground-state chemical reactivity via light–matter coherence in infrared cavities},
  journal   = {Science},
  volume    = {380},
  pages     = {1165-1168},
  year      = {2023},}

@incollection{hinds1990cavity,
  title={Cavity quantum electrodynamics},
  author={Hinds, EA},
  booktitle={Advances in atomic, molecular, and optical physics},
  volume={28},
  pages={237--289},
  year={1990},
  publisher={Elsevier}
}

@article{hopfield1958theory,
  title={Theory of the contribution of excitons to the complex dielectric constant of crystals},
  author={Hopfield, John J},
  journal={Physical Review},
  volume={112},
  number={5},
  pages={1555},
  year={1958},
  publisher={APS}
}

@article{houde2024matrix,
  title={Matrix decompositions in quantum optics: Takagi/autonne, bloch--messiah/euler, iwasawa, and williamson},
  author={Houde, Martin and McCutcheon, Will and Quesada, Nicol{\'a}s},
  journal={Canadian Journal of Physics},
  volume={102},
  number={10},
  pages={497--507},
  year={2024},
  publisher={Canadian Science Publishing, 123 Slater Street, Suite 610, Ottawa, Ontario~…}
}

@article{hu2020machine,
  title={Machine-learning-optimized aperiodic superlattice minimizes coherent phonon heat conduction},
  author={Hu, Run and Iwamoto, Sotaro and Feng, Lei and Ju, Shenghong and Hu, Shiqian and Ohnishi, Masato and Nagai, Naomi and Hirakawa, Kazuhiko and Shiomi, Junichiro},
  journal={Physical Review X},
  volume={10},
  number={2},
  pages={021050},
  year={2020},
  publisher={APS}
}

@article{hutchinson1989stochastic,
  title={A stochastic estimator of the trace of the influence matrix for Laplacian smoothing splines},
  author={Hutchinson, Michael F},
  journal={Communications in Statistics-Simulation and Computation},
  volume={18},
  number={3},
  pages={1059--1076},
  year={1989},
  publisher={Taylor \& Francis}
}

@book{jackson1911genauigkeit,
  title={{\"U}ber die Genauigkeit der Ann{\"a}herung stetiger Funktionen durch ganze rationale Funktionen gegebenen Grades und trigonometrische Summen gegebener Ordnung},
  author={Jackson, Dunham},
  year={1911},
  publisher={Dieterich'schen Universit{\"a}t--Buchdruckerei}
}

@article{jackson1912approximation,
  title={On approximation by trigonometric sums and polynomials},
  author={Jackson, Dunham},
  journal={Transactions of the American Mathematical society},
  volume={13},
  number={4},
  pages={491--515},
  year={1912},
  publisher={JSTOR}
}

@article{kang2024effect,
  title={Effect of crystal facets in plasmonic catalysis},
  author={Kang, Yicui and Jo{\~a}o, Sim{\~a}o M and Lin, Rui and Liu, Kang and Zhu, Li and Fu, Junwei and Cheong, Weng-Chon and Lee, Seunghoon and Frank, Kilian and Nickel, Bert and others},
  journal={Nature Communications},
  volume={15},
  number={1},
  pages={3923},
  year={2024},
  publisher={Nature Publishing Group UK London}
}

@article{kavokin2022polariton,
  title={Polariton condensates for classical and quantum computing},
  author={Kavokin, Alexey and Liew, Timothy CH and Schneider, Christian and Lagoudakis, Pavlos G and Klembt, Sebastian and Hoefling, Sven},
  journal={Nature Reviews Physics},
  volume={4},
  number={7},
  pages={435--451},
  year={2022},
  publisher={Nature Publishing Group UK London}
}

@article{killoran2019strawberry,
  title={Strawberry fields: A software platform for photonic quantum computing},
  author={Killoran, Nathan and Izaac, Josh and Quesada, Nicol{\'a}s and Bergholm, Ville and Amy, Matthew and Weedbrook, Christian},
  journal={Quantum},
  volume={3},
  pages={129},
  year={2019},
  publisher={Verein zur F{\"o}rderung des Open Access Publizierens in den Quantenwissenschaften}
}

@article{kim2016coherent,
  title={Coherent polariton laser},
  author={Kim, Seonghoon and Zhang, Bo and Wang, Zhaorong and Fischer, Julian and Brodbeck, Sebastian and Kamp, Martin and Schneider, Christian and H{\"o}fling, Sven and Deng, Hui},
  journal={Physical Review X},
  volume={6},
  number={1},
  pages={011026},
  year={2016},
  publisher={APS}
}

@article{evers2008anderson,
  title={Anderson transitions},
  author={Evers, Ferdinand and Mirlin, Alexander D},
  journal={Reviews of Modern Physics},
  volume={80},
  number={4},
  pages={1355--1417},
  year={2008},
  publisher={APS}
}

@article{mott1987mobility,
  title={The mobility edge since 1967},
  author={Mott, Nevill},
  journal={Journal of Physics C: Solid State Physics},
  volume={20},
  number={21},
  pages={3075--3102},
  year={1987}
}

@article{abrahams1979scaling,
  title={Scaling theory of localization: Absence of quantum diffusion in two dimensions},
  author={Abrahams, Elihu and Anderson, Philip W and Licciardello, Donald C and Ramakrishnan, Tiruppattur V},
  journal={Physical Review Letters},
  volume={42},
  number={10},
  pages={673},
  year={1979},
  publisher={APS}
}

@article{lane2024kernel,
  title={Kernel polynomial method for linear spin wave theory},
  author={Lane, Harry and Zhang, Hao and Dahlbom, David and Quinn, Sam and Somma, Rolando and Mourigal, Martin and Batista, Christian D and Barros, Kipton},
  journal={SciPost Physics},
  volume={17},
  number={5},
  pages={145},
  year={2024}
}

@article{taoli2022molecular,
  title={Molecular polaritonics: Chemical dynamics under strong light--matter coupling},
  author={Li, Tao E and Cui, Bingyu and Subotnik, Joseph E and Nitzan, Abraham},
  journal={Annual review of physical chemistry},
  volume={73},
  pages={43--71},
  year={2022},
  publisher={Annual Reviews}
}

@article{li2026molecular,
  title={For molecular polaritons, disorder and phonon timescales control the activation of dark states in the thermodynamic limit},
  author={Li, Tianchu and Venkatesh, Pranay and Shi, Qiang and Montoya-Castillo, Andr{\'e}s},
  journal={arXiv preprint arXiv:2603.06868},
  year={2026}
}

@article{liu2025absorption,
  title={Absorption spectra with kernel polynomial neural quantum states},
  author={Liu, Wei and Bi, Rui-Hao and Zhao, Chongxiao and Wang, Yu and Dou, Wenjie},
  journal={The Journal of Physical Chemistry Letters},
  volume={16},
  number={47},
  pages={12216--12222},
  year={2025},
  publisher={ACS Publications}
}

@article{mandal2023theoretical,
  title={Theoretical advances in polariton chemistry and molecular cavity quantum electrodynamics},
  author={Mandal, Arkajit and Taylor, Michael AD and Weight, Braden M and Koessler, Eric R and Li, Xinyang and Huo, Pengfei},
  journal={Chemical Reviews},
  volume={123},
  number={16},
  pages={9786},
  year={2023}
}

@article{mirek2021neuromorphic,
  title={Neuromorphic binarized polariton networks},
  author={Mirek, Rafa{\l} and Opala, Andrzej and Comaron, Paolo and Furman, Magdalena and Kr{\'o}l, Mateusz and Tyszka, Krzysztof and Seredynski, Bart{\l}omiej and Ballarini, Dario and Sanvitto, Daniele and Liew, Timothy CH and others},
  journal={Nano letters},
  volume={21},
  number={9},
  pages={3715--3720},
  year={2021},
  publisher={ACS Publications}
}

@article{mondal2025polariton,
  title={Polariton spectra under the collective coupling regime. I. Efficient simulation of linear spectra and quantum dynamics},
  author={Mondal, M Elious and Vamivakas, A Nickolas and Cundiff, Steven T and Krauss, Todd D and Huo, Pengfei},
  journal={The Journal of chemical physics},
  volume={162},
  number={1},
  year={2025},
  publisher={AIP Publishing}
}

@article{murphy2011generalized,
  title={Generalized inverse participation ratio as a possible measure of localization for interacting systems},
  author={Murphy, NC and Wortis, R and Atkinson, WA},
  journal={Physical Review B—Condensed Matter and Materials Physics},
  volume={83},
  number={18},
  pages={184206},
  year={2011},
  publisher={APS}
}

@inproceedings{musco2018stability,
  title={Stability of the Lanczos method for matrix function approximation},
  author={Musco, Cameron and Musco, Christopher and Sidford, Aaron},
  booktitle={Proceedings of the Twenty-Ninth Annual ACM-SIAM Symposium on Discrete Algorithms},
  pages={1605--1624},
  year={2018},
  organization={SIAM}
}

@article{nicacio2021williamson,
  title={Williamson theorem in classical, quantum, and statistical physics},
  author={Nicacio, F},
  journal={American Journal of Physics},
  volume={89},
  number={12},
  pages={1139--1151},
  year={2021},
  publisher={American Association of Physics Teachers}
}

@article{orgiu2015conductivity,
  title={Conductivity in organic semiconductors hybridized with the vacuum field},
  author={Orgiu, Emanuele and George, J and Hutchison, James Andell and Devaux, E and Dayen, Jean-Fran{\c{c}}ois and Doudin, Bernard and Stellacci, F and Genet, Cyriaque and Schachenmayer, J and Genes, Claudiu and others},
  journal={Nature materials},
  volume={14},
  number={11},
  pages={1123--1129},
  year={2015},
  publisher={Nature Publishing Group UK, London}
}

@article{pan2023remarkable,
  title={Remarkable heat conduction mediated by non-equilibrium phonon polaritons},
  author={Pan, Zhiliang and Lu, Guanyu and Li, Xun and McBride, James R and Juneja, Rinkle and Long, Mackey and Lindsay, Lucas and Caldwell, Joshua D and Li, Deyu},
  journal={Nature},
  volume={623},
  number={7986},
  pages={307--312},
  year={2023},
  publisher={Nature Publishing Group UK London}
}

@article{pandya2022tuning,
  title={Tuning the coherent propagation of organic exciton-polaritons through dark state delocalization},
  author={Pandya, Raj and Ashoka, Arjun and Georgiou, Kyriacos and Sung, Jooyoung and Jayaprakash, Rahul and Renken, Scott and Gai, Lizhi and Shen, Zhen and Rao, Akshay and Musser, Andrew J},
  journal={Advanced Science},
  volume={9},
  number={18},
  pages={2105569},
  year={2022},
  publisher={Wiley Online Library}
}

@article{perez2023simulating,
  title={Simulating molecular polaritons in the collective regime using few-molecule models},
  author={P{\'e}rez-S{\'a}nchez, Juan B and Koner, Arghadip and Stern, Nathaniel P and Yuen-Zhou, Joel},
  journal={Proceedings of the National Academy of Sciences},
  volume={120},
  number={15},
  pages={e2219223120},
  year={2023},
  publisher={National Academy of Sciences}
}

@article{ribeiro2018polariton,
  title={Polariton chemistry: controlling molecular dynamics with optical cavities},
  author={Ribeiro, Raphael F and Mart{\'\i}nez-Mart{\'\i}nez, Luis A and Du, Matthew and Campos-Gonzalez-Angulo, Jorge and Yuen-Zhou, Joel},
  journal={Chemical science},
  volume={9},
  number={30},
  pages={6325--6339},
  year={2018},
  publisher={The Royal Society of Chemistry}
}

@article{ribeiro2022multimode,
  title={Multimode polariton effects on molecular energy transport and spectral fluctuations},
  author={Ribeiro, Raphael F},
  journal={Communications Chemistry},
  volume={5},
  number={1},
  pages={48},
  year={2022},
  publisher={Nature Publishing Group UK London}
}

@article{feist2018polaritonic,
  title={Polaritonic chemistry with organic molecules},
  author={Feist, Johannes and Galego, Javier and Garcia-Vidal, Francisco J},
  journal={ACS Photonics},
  volume={5},
  number={1},
  pages={205--216},
  year={2018},
  publisher={ACS Publications}
}

@article{sandik2025cavity,
  title={Cavity-enhanced energy transport in molecular systems},
  author={Sandik, Gal and Feist, Johannes and Garc{\'\i}a-Vidal, Francisco J and Schwartz, Tal},
  journal={Nature Materials},
  volume={24},
  number={3},
  pages={344--355},
  year={2025},
  publisher={Nature Publishing Group UK London}
}

@article{schneider2013electrically,
  title={An electrically pumped polariton laser},
  author={Schneider, Christian and Rahimi-Iman, Arash and Kim, Na Young and Fischer, Julian and Savenko, Ivan G and Amthor, Matthias and Lermer, Matthias and Wolf, Adriana and Worschech, Lukas and Kulakovskii, Vladimir D and others},
  journal={Nature},
  volume={497},
  number={7449},
  pages={348--352},
  year={2013},
  publisher={Nature Publishing Group UK London}
}

@article{sharma2026toward,
  title={Toward Coherent Polaritonic Devices Operating at Room Temperature},
  author={Sharma, Addhyaya and Bader, Ezra and Yadav, Ravindra K and Obeso Jureidini, Juan Carlos and Reitz, Michael and Choi, Daegwang and Kaurav, Rishabh and Yuen-Zhou, Joel and Menon, Vinod M},
  journal={Nanophotonics},
  volume={15},
  number={17},
  pages={e70249},
  year={2026},
  publisher={Wiley Online Library}
}

@inproceedings{shih2021cufinufft,
  title={cuFINUFFT: a load-balanced GPU library for general-purpose nonuniform FFTs},
  author={Shih, Yu-hsuan and Wright, Garrett and And{\'e}n, Joakim and Blaschke, Johannes and Barnett, Alex H},
  booktitle={2021 IEEE International Parallel and Distributed Processing Symposium Workshops (IPDPSW)},
  pages={688--697},
  year={2021},
  organization={IEEE}
}

@article{smith2017disorder,
  title={Disorder-free localization},
  author={Smith, Adam and Knolle, Johannes and Kovrizhin, Dmitry L and Moessner, Roderich},
  journal={Physical review letters},
  volume={118},
  number={26},
  pages={266601},
  year={2017},
  publisher={APS}
}

@article{smorka2020electronic,
  title={Electronic transport through correlated electron systems with nonhomogeneous charge orderings},
  author={Smorka, Rudolf and {\v{Z}}onda, Martin and Thoss, Michael},
  journal={Physical Review B},
  volume={101},
  number={15},
  pages={155116},
  year={2020},
  publisher={APS}
}

@article{song2008dynamical,
  title={Dynamical mean field study of the two-dimensional disordered Hubbard model},
  author={Song, Yun and Wortis, R and Atkinson, WA},
  journal={Physical Review B—Condensed Matter and Materials Physics},
  volume={77},
  number={5},
  pages={054202},
  year={2008},
  publisher={APS}
}

@article{stumper2023localization,
  title={Localization and spectrum of quasiparticles in a disordered fermionic Dicke model},
  author={Stumper, Sebastian and Okamoto, Junichi},
  journal={arXiv preprint arXiv:2305.01664},
  year={2023}
}

@article{suyabatmaz2023vibrational,
  title={Vibrational polariton transport in disordered media},
  author={Suyabatmaz, Enes and Ribeiro, Raphael F},
  journal={The Journal of Chemical Physics},
  volume={159},
  number={3},
  year={2023},
  publisher={AIP Publishing}
}

@article{suyabatmaz2025polaritonic,
  title={Polaritonic control of blackbody infrared radiative dissociation},
  author={Suyabatmaz, Enes and Aroeira, Gustavo JR and Ribeiro, Raphael F},
  journal={The Journal of Physical Chemistry Letters},
  volume={16},
  number={30},
  pages={7530},
  year={2025}
}

@article{rozenman2018long,
  title={Long-range transport of organic exciton-polaritons revealed by ultrafast microscopy},
  author={Rozenman, Georgi Gary and Akulov, Katherine and Golombek, Adina and Schwartz, Tal},
  journal={ACS photonics},
  volume={5},
  number={1},
  pages={105--110},
  year={2018},
  publisher={ACS Publications}
}

@article{thomas2019,
  title={Tilting a ground-state reactivity landscape by vibrational strong coupling},
  author={A. Thomas and L. Lethuillier-Karl and K. Nagarajan and R. M. A. Vergauwe and J. George and T. Chervy and A. Shalabney and E. Devaux and C. Genet and J. Moran and T. W. Ebbesen},
  journal={Science},
  volume={363},
  number={6427},
  pages={615--619},
  year={2019},
  publisher={American Association for the Advancement of Science}
}

@article{thomas2016ground,
  title={Ground-state chemical reactivity under vibrational coupling to the vacuum electromagnetic field},
  author={Thomas, Anoop and George, Jino and Shalabney, Atef and Dryzhakov, Marian and Varma, Sreejith J and Moran, Joseph and Chervy, Thibault and Zhong, Xiaolan and Devaux, Elo{\"\i}se and Genet, Cyriaque and others},
  journal={Angewandte Chemie},
  volume={128},
  number={38},
  pages={11634--11638},
  year={2016},
  publisher={Wiley Online Library}
}

@article{herrera2020molecular,
  title={Molecular polaritons for controlling chemistry with quantum optics},
  author={Herrera, Felipe and Owrutsky, Jeffrey},
  journal={The Journal of chemical physics},
  volume={152},
  number={10},
  year={2020},
  publisher={AIP Publishing}
}

@article{tyagi2026machine,
  title={Machine-learning discovery of extreme coherent thermal transport governed by motif-level order in Si-Ge superlattices},
  author={Tyagi, Shubham and Fernandez, Julian G and Sebbar, Anass and Seoane, Natalia and Garcia-Loureiro, Antonio and Bescond, Marc},
  journal={npj Computational Materials},
  year={2026},
  publisher={Nature Publishing Group}
}

@article{xiang2020intermolecular,
  title={Intermolecular vibrational energy transfer enabled by microcavity strong light--matter coupling},
  author={Xiang, Bo and Ribeiro, Raphael F and Du, Matthew and Chen, Liying and Yang, Zimo and Wang, Jiaxi and Yuen-Zhou, Joel and Xiong, Wei},
  journal={Science},
  volume={368},
  number={6491},
  pages={665--667},
  year={2020},
  publisher={American Association for the Advancement of Science}
}

@article{vzonda2019gapless,
  title={Gapless regime in the charge density wave phase of the finite dimensional Falicov-Kimball model},
  author={{\v{Z}}onda, Martin and Okamoto, Junichi and Thoss, Michael},
  journal={Physical Review B},
  volume={100},
  number={7},
  pages={075124},
  year={2019},
  publisher={APS}
}

@article{vzonda2019nonequilibrium,
  title={Nonequilibrium charge transport through Falicov-Kimball structures connected to metallic leads},
  author={{\v{Z}}onda, Martin and Thoss, Michael},
  journal={Physical Review B},
  volume={99},
  number={15},
  pages={155157},
  year={2019},
  publisher={APS}
}

@article{weight2025stochastic,
  title={Stochastic-Chebyshev-expansion approach for the simulation of linear polariton spectroscopy in the collective-coupling regime},
  author={Weight, Braden M and Huo, Pengfei},
  journal={Physical Review A},
  volume={112},
  number={1},
  pages={013713},
  year={2025},
  publisher={APS}
}

@article{weisse2006kernel,
  title={The kernel polynomial method},
  author={Wei{\ss}e, Alexander and Wellein, Gerhard and Alvermann, Andreas and Fehske, Holger},
  journal={Reviews of modern physics},
  volume={78},
  number={1},
  pages={275--306},
  year={2006},
  publisher={APS}
}

@article{williamson1936algebraic,
  title={On the algebraic problem concerning the normal forms of linear dynamical systems},
  author={Williamson, John},
  journal={American journal of mathematics},
  volume={58},
  number={1},
  pages={141--163},
  year={1936},
  publisher={JSTOR}
}

@article{xu2023ultrafast,
  title={Ultrafast imaging of polariton propagation and interactions},
  author={Xu, Ding and Mandal, Arkajit and Baxter, James M and Cheng, Shan-Wen and Lee, Inki and Su, Haowen and Liu, Song and Reichman, David R and Delor, Milan},
  journal={Nature Communications},
  volume={14},
  number={1},
  pages={3881},
  year={2023},
  publisher={Nature Publishing Group UK, London}
}

@article{xu2026neural,
  title={Neural Networks with Exciton-Polariton Waveguides},
  author={Xu, Huawen and Bao, Ruiqi and Tian, Lingyu and Gan, Yusong and Gao, Junfeng and Matuszewski, Michal and Xiong, Qihua and Liew, Timothy},
  journal={arXiv preprint arXiv:2611.05846},
  year={2026}
}

@article{ying2026vibrational,
  title={Vibrational Dressing of Collective Molecular Polaritons: A Scalable Green's-Function Theory},
  author={Ying, Wenxiang and Galperin, Michael and Nitzan, Abraham},
  journal={arXiv preprint arXiv:2610.20912},
  year={2026}
}

@article{wei2019low,
  title={Low-threshold polariton lasing in a highly disordered conjugated polymer},
  author={Wei, Mengjie and Rajendran, Sai Kiran and Ohadi, Hamid and Tropf, Laura and Gather, Malte C and Turnbull, Graham A and Samuel, Ifor DW},
  journal={Optica},
  volume={6},
  number={9},
  pages={1124--1129},
  year={2019},
  publisher={Optical Society of America}
}

@article{lu2025harnessing,
  title={Harnessing phonon polaritons for dynamic and sensitive hydrogen detection in the mid-infrared},
  author={Lu, Guanyu and Vaghefi Esfidani, S Maryam and Lee, Jongsu and Kulkarni, Sachin P and Wang, Yicheng and Hershey, Matthew and North, Jamie D and Aydin, Koray and Folland, Thomas G and Swearer, Dayne F},
  journal={ACS nano},
  volume={19},
  number={37},
  pages={33080--33090},
  year={2025},
  publisher={ACS Publications}
}

@article{zou2026calcite,
  title={Calcite Phonon Polaritons for Mid-Infrared Molecular and Refractive-Index Sensing},
  author={Zou, Yixin and Huang, Cuiyi and Chen, Qinmiao and Cai, Yuhui and Ou, Chuying and Xie, Jianing and Fan, Bingfeng and Li, Yongyao and Huang, Jiayao and Cao, Luyu and others},
  journal={ACS Photonics},
  volume={13},
  number={5},
  pages={1319--1329},
  year={2026},
  publisher={ACS Publications}
}
\end{document}